\documentclass[conference]{IEEEtran}
\IEEEoverridecommandlockouts
\usepackage[T1]{fontenc}  
\usepackage{mathptmx}
\usepackage{graphicx}
\usepackage{booktabs}
\usepackage{tabularx}
\usepackage{listings}
\usepackage{xcolor}
\usepackage[nosort,nocompress]{cite}
\usepackage{url}
\usepackage[hidelinks]{hyperref}
\hypersetup{pdftitle={Codelets: One Source for Device-Side Asynchronous Execution and Synchronous Fallback}, pdfauthor={Jiangning Liu and Hao Liu}, pdfkeywords={codelets, device-side dependency graphs, asynchronous execution, synchronous fallback, multi-controller collectives}}
\begin{document}
\title{Codelets: One Source for Device-Side Asynchronous Execution and Synchronous Fallback}
\author{\IEEEauthorblockN{Jiangning Liu}\IEEEauthorblockA{jiangning.liu@amperecomputing.com\\Ampere Computing}\and\IEEEauthorblockN{Hao Liu\textsuperscript{*}}\IEEEauthorblockA{liuhaots@163.com\\{*}Work done while at Ampere Computing}}
\maketitle
\begin{abstract}
CUDA-like languages make data-parallel kernels convenient, but their conventional asynchronous interface is host-driven: host code launches kernels and enqueues memory operations into streams, records events, and synchronizes at an appropriate boundary. When a device-resident controller discovers fine-grained work dynamically, conventional device-side control code is commonly synchronous; applications that need an asynchronous task model on the device typically introduce a custom task runtime and manage task descriptors and argument storage explicitly.

This paper presents codelets, an extension to a CUDA-like heterogeneous C/C++ model that introduces an asynchronous \texttt{\_\_codelet\_\_} function kind. A designated device-resident controller thread executing ordinary device control code dispatches codelets with explicit dependence handlers, constructing a device-resident dependency graph, and later joins it through \texttt{ac\_start}, which completes the graph work required by its selected handler and reconnects codelet execution to the controller's synchronous control flow. Compiler-generated stubs marshal arguments from a synchronous activation record into a runtime-managed invocation context and reconstruct them at the codelet entry. The same source can also execute synchronously, subject to data-race and side-effect restrictions. We present the programming model, its argument transfer and control-flow correctness discipline, its extension to multiple controllers, and the implementation support needed to realize it.

\end{abstract}
\section{Introduction}
CUDA established a productive kernel-launch model for accelerator programming \cite{ref1}. Its success has inspired portable models such as OpenCL \cite{ref2}, OpenMP target offload, and SYCL. These systems make parallel computation accessible, but asynchrony is usually represented outside the device program: a host creates queues or streams, submits kernels and transfers, records events, and waits at an appropriate boundary. This split is effective for bulk-synchronous pipelines, yet becomes awkward when a device-resident controller discovers fine-grained work and its dependencies dynamically.

CUDA Dynamic Parallelism allows a kernel to launch child grids, but retains a parent--child execution hierarchy. Analyses of dynamic parallelism show that the launch model and overheads deserve careful treatment \cite{ref3,ref4}. General task runtimes offer richer dependency-graph semantics, but their interfaces are normally separate from a kernel's ordinary call structure. Programmers consequently cross an abstraction boundary where they need to reason about argument lifetimes, data visibility, and synchronization.

We propose a small language extension that makes that boundary explicit while retaining a single heterogeneous source language. A function annotated \texttt{\_\_codelet\_\_} is an asynchronously executable device unit. The controller creates a graph node through \texttt{ac\_core\_v}, receives a dependence handler, and supplies predecessor handlers for the node. A later \texttt{ac\_start} establishes a synchronous cut, a join: the graph work required by the selected dependence handler completes before subsequent synchronous control continues. The source interface resembles a function call; underneath, the compiler and runtime carry out the cross-lifetime transfer themselves.

This paper makes five contributions: (1) a model for codelets, dependence handlers, and a device-side join; (2) compiler/runtime argument marshalling; (3) a dominance-based discipline for divergent control flow; (4) an extension of the model to multiple controllers; and (5) a comparison with adjacent models.

\section{Background And Motivation}
\textbf{Terminology.} ACAI (Ampere Computing Accelerator Interface) is our research programming model, implemented by the AMPCC (Ampere C/C++ Compiler) research compiler prototype. ACAI defines the codelet extension described here. API and ABI stand for application programming interface and application binary interface, respectively. A codelet dependency graph (a directed acyclic graph) records asynchronous codelet dependences, while a control-flow graph (CFG) records the possible paths of synchronous control code.

An ordinary device function call is synchronous: the callee's activation record is nested within the caller's, so its arguments are read from storage whose lifetime the call itself guarantees, its return is its completion, and its writes are visible when the caller resumes. Asynchronous submission surrenders each of these properties. It returns a handle before the submitted work executes or completes, and no caller frame is guaranteed to outlive that work. Correctness then requires an independently managed argument representation, an explicit completion relation, and a memory-visibility rule.

Host CUDA streams are a familiar asynchronous model. They can overlap transfers and kernels, with in-stream order and event-based ordering across streams. Their use has been studied for throughput-oriented pipelines \cite{ref5,ref6}. The host owns stream construction and normally mediates dependencies, however. A device controller that repeatedly sends small jobs to a host queue increases control traffic and fragments its control logic.

Prior task-graph and asynchronous-many-task research shows how explicit nodes and dependences can organize heterogeneous execution \cite{ref7,ref8,ref9,ref10,ref11,ref12}. These approaches motivate a device-resident dependency graph, but do not themselves specify how an ordinary CUDA-like device function safely passes typed arguments into an asynchronously executing function, how completion of that work is joined within the device program's own control flow, or how the same source executes synchronously when graph execution support is unavailable.

Codelets close these gaps in three ways. First, codelets remove boilerplate from dispatch: a variadic call whose trailing arguments are checked against the \texttt{\_\_codelet\_\_} declaration lets the compiler generate a wrapper and supports arbitrary arity; the generated wrapper is also what carries the typed arguments into the asynchronous callee. Second, a dispatch returns a dependence handler that identifies its node for later dependences, while \texttt{ac\_start} reconnects the asynchronous region to synchronous code, making the boundary easy to audit. Third, a target without graph support can lower a legal graph epoch (one controller's dispatch region closed by its \texttt{ac\_start}) to synchronous calls in topological order. The source then supports functional debugging before execution on asynchronous hardware.

\section{Programming Model}
The CUDA C++ programming model uses execution-space specifiers, recognized by NVIDIA's nvcc compiler driver, to separate a function's execution space from the source file in which it is written. A \texttt{\_\_host\_\_} function executes on the CPU and performs host control. In the conventional host-initiated path, the host launches a \texttt{\_\_global\_\_} kernel through a CUDA kernel-launch expression; the kernel executes as a grid on the device. A \texttt{\_\_device\_\_} function also executes on the device, but is invoked synchronously by device control code and follows the caller's ordinary register/stack calling convention \cite{ref13}.

Single-source heterogeneous compilation lets these function states be mixed in one C/C++ translation unit. Host and device code can consequently share source declarations, types, templates, constants, and the permitted symbol names that form their common interface; the programmer does not need to duplicate an interface solely because it crosses the host/device boundary. This is source-level sharing, not a claim that host and device images have one address space or that every symbol denotes the same storage at runtime. The compiler can and should preserve host/device symbol and address isolation where the target requires it.

ACAI adds \texttt{\_\_codelet\_\_}, an asynchronous function state whose source also admits synchronous lowering. A \texttt{\_\_global\_\_} function is launched from the host, a \texttt{\_\_device\_\_} function executes synchronously on the device, and a \texttt{\_\_codelet\_\_} function is asynchronously invoked only through a graph-dispatch API. Our prototype header spells it as a standard compiler attribute, shown in Listing 1.

\begin{lstlisting}[float=tb,caption={Prototype-header spelling of the \_\_codelet\_\_.}]
#define __codelet__ __attribute__((codelet))
\end{lstlisting}

The AMPCC front end recognizes the codelet attribute and applies ACAI's function-state, call-legality, stub-generation, and device-image rules. Consequently, ACAI codelet support can be introduced through the header and compiler attribute handling rather than a separate C/C++ grammar. The same source-level declarations and type system now bridge not only host and device code, but also synchronous device control and asynchronous codelet execution. The generated heap-resident invocation context preserves typed values across that latter boundary, so asynchronous execution shares the codelet's source-level symbols and prototype without borrowing the synchronous caller's stack frame.

\par\vspace{8pt}
\noindent\begin{minipage}{\columnwidth}
\centering
\includegraphics[width=\columnwidth]{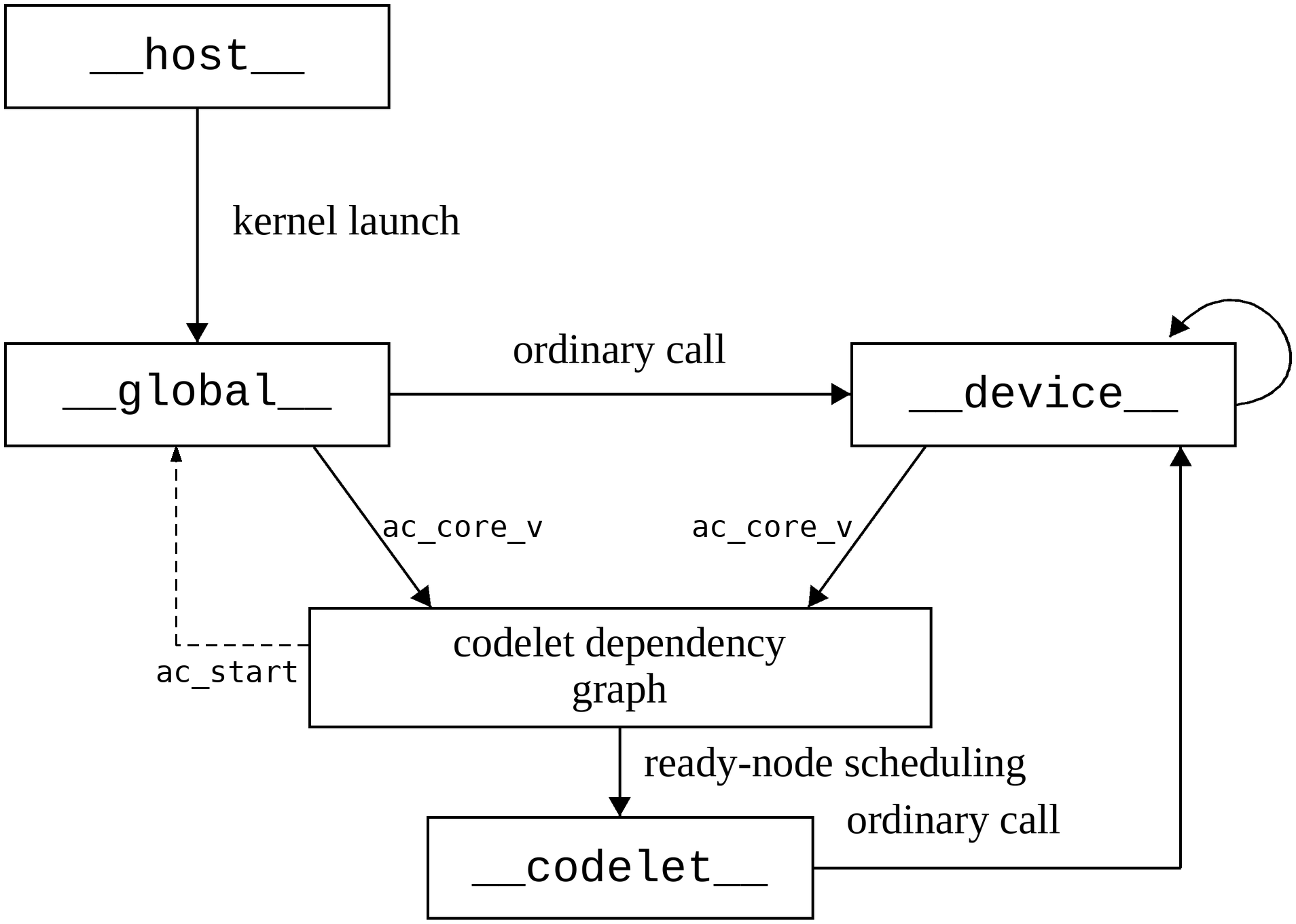}
\par\makeatletter
\refstepcounter{figure}\@makecaption{Fig. \thefigure}{Legal invocation flow. \texttt{ac\_core\_v} adds a graph node rather than directly calling a codelet; no dispatch originates from \texttt{\_\_codelet\_\_}. The designated controller thread constructs and joins the graph; the dashed \texttt{ac\_start} arrow marks execution returning to the controller at the join, not a call; the \_\_device\_\_ self-loop denotes an ordinary synchronous device call.}
\makeatother
\end{minipage}
\par\vspace{8pt}

Figure 1 makes the legal invocation paths explicit: the host launches a global function, and global code makes ordinary synchronous calls to device functions. A controller is the dynamic invocation of this ordinary device control code that constructs a codelet epoch and subsequently joins it; in the basic model, one designated device-resident controller thread plays this role for each graph. Dispatches through \texttt{ac\_core\_v} and their \texttt{ac\_dep} values are local to that controller: a dispatch constructs a graph node; it is not an ordinary call to the codelet body. After dispatch, the controller continues in ordinary synchronous control flow, while the graph execution engine retains the constructed nodes and edges without executing them. In graph-enabled execution, the epoch's graph executes when the controller reaches \texttt{ac\_start}: the join triggers execution, and each codelet then runs on an accelerator core after the codelets named by its dependence handlers have completed. A codelet cannot construct child graph nodes or serve as a controller. Its body runs synchronously and may call \texttt{\_\_device\_\_} functions like other device code, but it cannot invoke another codelet, directly or through \texttt{ac\_core\_v}, and it cannot call \texttt{ac\_start}: work dispatched from inside a codelet would belong to no epoch and could never be joined. A graph epoch is the graph-construction region that begins with the controller's first dispatch after kernel entry or after the preceding epoch's join, and ends at its subsequent \texttt{ac\_start} boundary. Graph construction is therefore non-nested.

\vspace{8pt}
\noindent\begin{minipage}{\columnwidth}
\begin{lstlisting}[caption={Conditional-diamond graph construction by the controller thread.}]
__global__ static void build_and_run_epoch(Result *result,
                                int run_verify) {
  /* Executed by the designated controller thread. */
  ac_dep seed = ac_core_v(0, 0, 0, initialize, result);
  ac_dep a = ac_core_v(seed, 0, 0, produce, result, 0, 7);
  ac_dep b = ac_core_v(seed, 0, 0, produce, result, 1, 35);
  ac_dep sum = ac_core_v(a, b, 0, reduce, result);
  ac_dep terminal;
  if (run_verify)
   terminal = ac_core_v(sum, 0, 0, verify, result);
  else
   terminal = ac_core_v(sum, 0, 0, publish, result);
  ac_start(terminal, 0, 0);
  result->observed = result->tail;
}
\end{lstlisting}
\end{minipage}
\par

\vspace{8pt}
\noindent\begin{minipage}{\columnwidth}
\begin{lstlisting}[caption={Executable codelet bodies for the conditional-diamond test. verify and publish distinguish the two terminal branches.}]
__codelet__ static void initialize(Result *result) {
  result->seed = 1;
}
__codelet__ static void produce(Result *result, int slot,
     int value) {
  result->value[slot] = result->seed * value;
}
__codelet__ static void reduce(Result *result) {
  result->total = result->value[0] + result->value[1];
}
__codelet__ static void verify(Result *result) {
  result->tail = result->total == 42 ? 1 : -1;
}
__codelet__ static void publish(Result *result) {
  result->tail = result->total;
}
\end{lstlisting}
\end{minipage}
\par
\vspace{8pt}

The controller code of Listing 2 uses the representative dispatch interface, as implemented by AMPCC. In this example, the controller evaluates the branch condition run\_verify while it constructs the graph and therefore dispatches exactly one terminal codelet: verify or publish. The selected terminal codelet runs later, after reduce has completed. The executable codelet bodies used by the graph construction are shown in Listing 3. Their distinct terminal values make both the selected branch and its result's visibility to the synchronous consumer observable.

\subsection{The codelet interface}
Table I summarizes the codelet interface.

\begin{table}[!t]
\centering
\caption{Codelet Interface.}
\small
\begin{tabular}{@{}p{0.31\columnwidth}p{0.65\columnwidth}@{}}
\toprule
Entity & Semantics \\
\midrule
\texttt{ac\_core\_v} & \texttt{ac\_core\_v(p0, p1, p2, f, args...)} creates a node for codelet \texttt{f} with up to three predecessor handlers and typed arguments; returns its dependence handler, or \texttt{AC\_DEP\_INVALID} if dispatch fails. \\
\texttt{ac\_start} & \texttt{ac\_start(h, 0, 0)} returns after the node identified by \texttt{h} and its required predecessor work have finished. \\
\texttt{ac\_n2one} & \texttt{ac\_n2one(h, start, range, stride)} converges the dependence handler \texttt{h} across the controller group selected by \texttt{(start, range, stride)}; the returned handler is ready once the predecessor work of every participating controller has completed. \\
\texttt{ac\_one2n} & \texttt{ac\_one2n(h, start, range, stride)} makes a converged collective completion available again to every member of the same controller group. \\
\texttt{ac\_dep} & The data type of dependence handlers: an opaque value returned by \texttt{ac\_core\_v}, \texttt{ac\_n2one}, or \texttt{ac\_one2n}; it supplies a predecessor or join target and carries no application data. \\
\texttt{ac\_thread\_id} & A compiler-defined global variable (keyword): its value identifies the controller executing the device control code. \\
\texttt{AC\_DEP\_INVALID} & Result of a failed dispatch. It must not be used as a predecessor or passed to \texttt{ac\_start}. \\
\bottomrule
\end{tabular}
\end{table}

Let G = (V,E) be the graph built in one graph-building epoch. A call \texttt{ac\_core\_v}(p0,p1,p2,f,args...) creates a node v $\in$ V for codelet f, returns its dependence handler hv, and adds (pi,hv) for each non-null predecessor handler. At the source level, a handler value of type \texttt{ac\_dep} is opaque: it denotes the single node whose dispatch returned it. Passing such a value as a predecessor adds an edge from that node to the node being created; passing it to \texttt{ac\_start} selects that node and its transitive predecessor work. The handler value 0 is the null handler: it denotes no predecessor, and padding a predecessor slot or an \texttt{ac\_start} argument with it adds no edge and selects no work. A handler position holds whatever value its expression has at dispatch: the expression is evaluated once by the controller when the dispatch executes, and the graph records the node that value denotes; it is not re-evaluated when the selected work executes. The selection is exact: the epoch's execution consists of the selected subgraph, and a codelet dispatched in the epoch but outside that subgraph does not execute. Runtime completion tracking is opaque, and the handler carries no application data.

The name of the dispatch function, \texttt{ac\_core\_v}, records two aspects of the interface. The \_core component denotes dispatch of a codelet to accelerator cores, rather than an ordinary synchronous device call. The \_v component denotes a variadic parameter interface: the trailing \texttt{args...} in the model correspond to the C/C++ ... implementation mechanism. This permits arbitrary codelet parameter arity while the compiler checks each supplied trailing argument against the declared, typed \texttt{\_\_codelet\_\_} prototype before constructing its invocation context.

\texttt{ac\_start}(h, 0, 0) selects work needed to complete h, runs ready nodes in a dependency-respecting order, and does not return to its synchronous caller until that completion occurs. In the current single-controller configuration, it blocks that controller's ordinary device control flow. Interaction between controllers is specified separately in Section V. \texttt{ac\_start} describes the required semantic property, not a particular scheduling mechanism.

Three slots bound the direct predecessors a single dispatch can name, not its transitive dependencies. A codelet that must wait for more than three predecessors can be dispatched behind an intermediate node, whose dispatch collects one group of handlers. The same construction gives \texttt{ac\_start} a single handler covering several independent chains, joined at a shared intermediate node; its remaining two arguments are always the null handler. Listing 4 shows the pattern, with an empty codelet \texttt{nop} as the intermediate node.

\vspace{8pt}
\noindent\begin{minipage}{\columnwidth}
\begin{lstlisting}[caption={Fan-in beyond three predecessors through an intermediate node.}]
__codelet__ static void nop(void) { }
ac_dep ht = ac_core_v(h1, h2, h3, nop);
ac_dep hl = ac_core_v(ht, h4, h5, f, args...);
\end{lstlisting}
\end{minipage}
\par

\subsection{Argument transfer and ownership}
The typed codelet prototype is the portability invariant between synchronous and asynchronous execution. In a synchronous lowering, the compiler emits an ordinary call to that prototype and uses the target's normal calling convention (registers, stack slots, or both) to transfer its arguments. The compiler derives the asynchronous transport from the same prototype: a generated stub packs the arguments into an invocation context at dispatch, and a generated wrapper reconstructs the ordinary typed call at execution. The codelet body therefore retains the same declaration and type semantics in either execution mode.

The argument values for that conventional call cannot be read later, when the codelet is ready to run. A codelet may start only after its dependence handlers have been resolved, and by then the dispatching code has moved on: its outgoing argument registers may have been reused, and its stack frame may have been destroyed by a return. The values must therefore be captured at dispatch time. At asynchronous dispatch, the compiler generates a typed stub that (1) derives a serialized layout from the codelet prototype, including field alignment and size, (2) allocates a heap-resident invocation context, (3) packs argument values and the codelet entry into that context, and (4) submits the entry wrapper and context to the runtime. On a successful dispatch, ownership of the context transfers from the stub to the runtime's dependence-handler/job record; the caller may then leave its stack frame without invalidating the asynchronous call.

When the runtime schedules a ready codelet, the codelet's generated entry wrapper unpacks each heap-resident field according to the original parameter type and calls the real codelet body through the normal target ABI, placing each reconstructed argument in registers or stack locations as appropriate. Heap packing is consequently an asynchronous transport ABI, not a different source-level prototype or a replacement for the native calling convention at codelet execution.

Listing 5 gives conceptual pseudo code for this generated transport path. The compiler emits the packing and unpacking operations from the declared codelet prototype at compile time; the ACAI runtime does not need to recover types from the variadic argument values, and treats the invocation context as opaque.

\begin{lstlisting}[float=tb,caption={Compiler-generated dispatch stub and entry wrapper. The ellipsis denotes arguments whose layout is known from the declared codelet prototype.}]
ac_dep dispatch_stub(p0, p1, p2, codelet_f, ...) {
  Layout layout = compiler_layout_for(codelet_f);
  Context *ctx = runtime_allocate(layout.context_size);
  if (ctx == NULL) return AC_DEP_INVALID;

  ctx->predecessors = {p0, p1, p2};
  ctx->body = codelet_f;
  ctx->wrapper = compiler_wrapper_for(codelet_f);
  compiler_pack(ctx->payload, layout, ...);

  // submit_codelet binds ctx->completion
  // ownership transfers on success
  ac_dep h = submit_codelet(ctx);
  if (h == AC_DEP_INVALID) runtime_release(ctx);
  return h;
}

/* Invoked by the graph execution engine after all
     predecessor dependences resolve. */
void codelet_wrapper(Context *ctx) {
  LocalArguments a = compiler_unpack(ctx->payload,
      compiler_layout_for(ctx->body));
  call_with_native_abi(ctx->body, a);
  runtime_signal_completion(ctx->completion);
  runtime_release(ctx);
}
\end{lstlisting}

Figure 2 separates the synchronous dispatch-time action from ready-codelet execution. Completion and release are the wrapper's responsibility: after the codelet body returns, the wrapper signals completion and releases the context exactly once, in its epilogue. The manager must also free the context if submission fails, and must prevent double release on error paths.

\par\vspace{8pt}
\noindent\begin{minipage}{\columnwidth}
\centering
\includegraphics[width=\columnwidth]{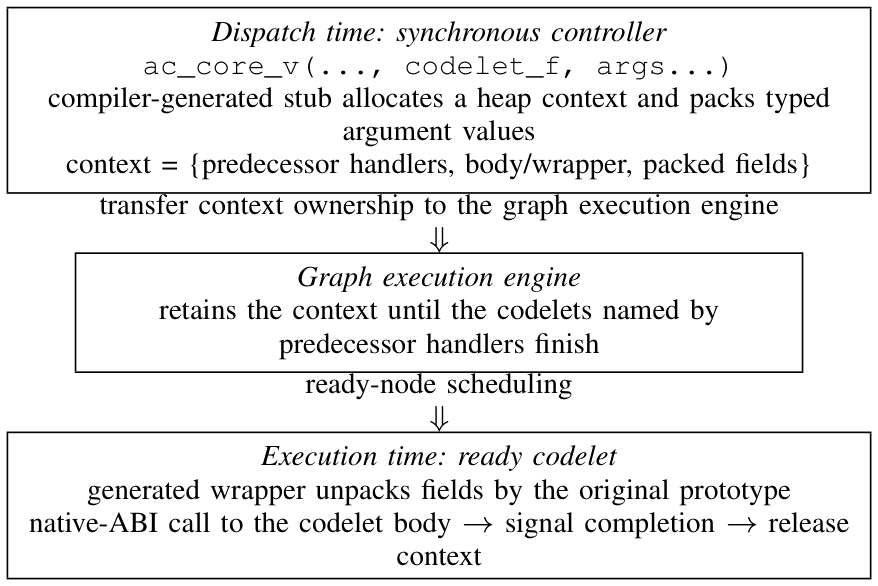}
\par\makeatletter
\refstepcounter{figure}\@makecaption{Fig. \thefigure}{Argument transfer across the asynchronous boundary. Packing copies argument values out of the dispatcher's activation record at dispatch time; unpacking reconstructs the ordinary typed call only when the codelet is ready.}
\makeatother
\end{minipage}
\par\vspace{8pt}

The front end must require exact agreement between trailing dispatch arguments and the codelet declaration. For a pointer parameter, the pointer value is copied but its pointee is not deep-copied. The programmer must therefore ensure pointee lifetime and express every required read/write ordering with dependence handlers or a synchronous boundary. Parameter copying decouples the codelet's argument lifetime from the dispatcher's activation record; it does not prevent arbitrary shared-memory races. This treatment rests on an address-space premise: the controller and the codelets it dispatches share one device address space, so a pointer value formed by the controller names the same storage when a codelet dereferences it. The prototype's simulator provides that shared space. The model does not define dispatch across disjoint address spaces, where pointees would have to be translated or copied by value.

\subsection{Synchronous fallback}
On a target without graph execution, the same asynchronous source can execute synchronously through three mechanisms, which an implementation may use separately or in combination. At build time, the compiler can retain dispatch-time type checks and lower each graph epoch to typed calls in a topological order. An execution-time runtime can also accept the ordinary dispatch operations, retain their dependence handlers, and run the ready codelets synchronously, for example, by draining the graph in topological order at \texttt{ac\_start}. In a build without ACAI support, the interface header can realize the dispatch operations by preprocessor elision, expanding each dispatch to a direct call returning a dummy handler and \texttt{ac\_start} to a no-op. None of these ways requires the programmer to rewrite the asynchronous graph source or to insert direct calls.

\vspace{8pt}
\noindent\begin{minipage}{\columnwidth}
\begin{lstlisting}[caption={Conceptual synchronous execution of the graph epoch in Listing 2, produced by build-time compiler lowering or execution-time runtime support, or by preprocessor elision in the interface header.}]
/* Implementation form; not user-written source. */
__global__ static void build_and_run_epoch(Result *result,
                                int run_verify) {
  initialize(result);
  produce(result, 0, 7); // direct typed invocations
  produce(result, 1, 35); // in construction order
  reduce(result);
  if (run_verify)
   verify(result);
  else
   publish(result);
  result->observed = result->tail; // synchronous consumer
}
\end{lstlisting}
\end{minipage}
\par
\vspace{8pt}

Listing 6 shows the conceptual synchronous execution of the graph-building epoch in Listing 2; it is an implementation representation, not legal user-written calls to a \texttt{\_\_codelet\_\_} function. These three mechanisms are valid only for a well-formed dependency graph whose edges represent all required ordering and whose codelets are data-race free. Effects of codelets unordered by the graph must be disjoint or order-independent under the language memory model. Synchronous fallback does not preserve timing, overlap, sibling completion order, or intentional races. Same source must mean the same specified result, not the same accidental schedule.

The dependency edges of an epoch induce a partial order on codelet execution. The graph execution engine may run independent codelets concurrently, but every execution respects this order; synchronous execution instead selects one deterministic topological order. Under the single-controller model, a dependence handler is available only after its \texttt{ac\_core\_v} invocation has created the associated node, so every edge points from an earlier-created node to a later-created one, and the controller's dispatch order is itself a valid topological order for a well-formed epoch. Under the stated restriction on unordered effects, and under the controller-access condition of Section IV (Rule 4), the synchronous consumer after \texttt{ac\_start} has the same specified result in both modes. Independent codelets lose parallel overlap, but not their specified dependence relation. Appendix A gives a compact test in which the two modes execute the same source with different interleavings.

\par\vspace{8pt}
\noindent\begin{minipage}{\columnwidth}
\centering
\includegraphics[width=\columnwidth]{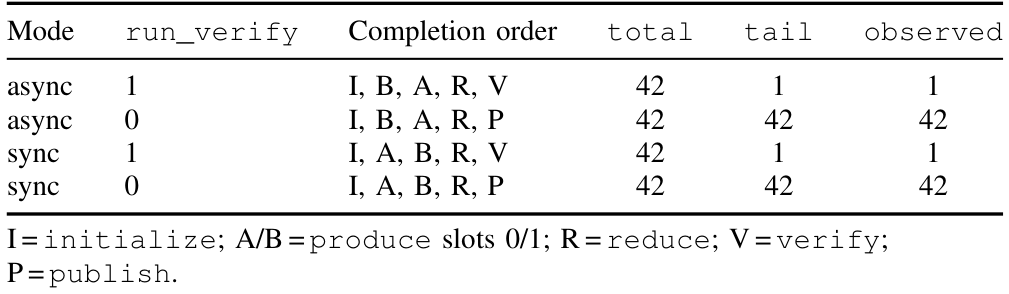}
\par\makeatletter
\refstepcounter{table}\@makecaption{Table \thetable}{Illustrative Legal Schedules Of The Conditional-Diamond Epoch.}
\makeatother
\end{minipage}
\par\vspace{8pt}

Table II summarizes illustrative legal schedules for both terminal branches. Because A and B are unordered, an asynchronous run may complete B before A; the table shows one such trace, whereas synchronous lowering retains construction order. The schedules are illustrative, not observed simulator traces; the current executor executes codelets in insertion order by default (Appendix B). Whichever realization is selected, the fallback must enforce the same happens-before relation at the logical \texttt{ac\_start} boundary. Both paths produce the same total, and the ordinary assignment to \texttt{observed} after the join is the concrete synchronous consumer: it must read the value written by the selected terminal codelet in either execution mode.

The fallback is valuable because it supplies a deterministic reference for tests, allows debugging on an emulator, and isolates graph-construction errors from scheduler errors.

\section{Control-Flow And Dependency-Graph Well-Formedness}
Correct dependencies alone do not make an epoch safe. The graph is not written down directly; it is computed by a sequential controller program through dependence handlers. A handler is an ordinary value in the controller's control-flow graph (CFG): a dispatch produces it, assignments copy it, and $\varphi$-functions merge it at control-flow joins and loop headers, as with any SSA value. What distinguishes the handler is what it denotes, a node of the dependency graph. Using a handler as a predecessor argument to \texttt{ac\_core\_v} is an ordinary use of a CFG value, and that use adds an edge to the graph. The def-use chains of handlers are therefore the edges of the dependency graph.

Correctness has one part in each graph, the CFG and the dependency graph. In the CFG, dominance determines whether a handler value is defined, or unambiguously merged by a $\varphi$-function, at each use: a node x dominates y when every entry-to-y path passes through x, and x post-dominates y when every y-to-exit path passes through x \cite{ref14}. In the dependency graph, \texttt{ac\_start}(t, 0, 0) covers the node selected by t and its transitive predecessors, the subgraph G\_t, and post-dominance is taken relative to t: v post-dominates u in G\_t when every directed path from u to t passes through v. Post-dominance is thus the same relation in both graphs, an unavoidable point on the way to an exit. Only the graph and the exit change: the controller's CFG and its exit block in one case, G\_t and the node selected by \texttt{ac\_start} in the other. Let the CFG contain a dispatch, a join, and a synchronous use of graph-produced data. Well-formedness requires the two parts to agree at the join: the join must be unavoidable in the CFG on every path that dispatched the work, and the handler it receives must cover that work in the dependency graph. The handler is also the connection to established program-dependence reasoning \cite{ref15}: its def-use chains are data dependences of the controller and, simultaneously, the dependence edges of the codelet graph.

The following four conditions are semantic well-formedness requirements, not optional programming advice. The first three conditions govern the dependence handlers and the join. The fourth governs the controller's own accesses to shared storage, which the graph does not represent. Programmers express handlers and joins in ordinary source control flow; they need not prove dominance manually. For statically decidable cases with controller-local handlers and direct def-use chains, the compiler can verify the CFG, SSA, and graph-coverage conditions, synthesize an unambiguous merge where appropriate, and diagnose violations.

\textbf{Rule 1: Defined handlers.} A dependence-handler definition must dominate every use, or a CFG $\varphi$-function must supply an unambiguous handler on every incoming path. A path that creates no work must contribute a valid no-work handler, or the later use must be guarded accordingly.

\textbf{Rule 2: Closed required work.} For every dispatched codelet whose effects must complete within the epoch, the node selected by the relevant join handler must be that codelet or a node reachable from it in the dependency graph. The join's block must also post-dominate the dispatch block on every source path requiring that completion. Otherwise a path can escape the epoch while buffers or asynchronous writes remain live.

\textbf{Rule 3: Safe synchronous observation.} If a block synchronously consumes a value produced by a codelet, the relevant join must dominate that block and must cover that producer under Rule 2. The join is a control and memory-visibility boundary, not a mere scheduling request.

\textbf{Rule 4: Ordered controller accesses.} A dispatch publishes a codelet's inputs: argument values are captured at dispatch, and earlier controller writes to shared storage are visible to the codelet. Between a dispatch and the epoch's join, the controller must not write storage the epoch's codelets access, nor read storage they write. Storage the codelets only read may be read freely.

The four rules are the conditions on which the model's guarantees rest, including the equivalence of asynchronous execution and synchronous fallback. Because \texttt{ac\_start} is the only join the model provides, coverage must be arranged within the epoch itself, through the fan-in construction of Listing 4 where necessary. The model does not define dispatched work whose completion no join requires.

In operational terms, an epoch opens at the controller's first dispatch after kernel entry or after the preceding epoch's join, and it closes at that epoch's \texttt{ac\_start}. A dependence handler is created by a dispatch in the epoch and is meaningful only within that epoch: it may be consumed as a predecessor by later dispatches in the same epoch or selected by the closing \texttt{ac\_start}, and it has no meaning after the join. Within the selected subgraph, a codelet becomes eligible for execution when the codelets named by its dependence handlers have completed, and the execution engine advances eligible codelets independently of the controller, including while the controller is blocked at \texttt{ac\_start}. The join is also the visibility boundary of the epoch: the effects of every codelet covered by the selected handler are visible to the synchronous code that resumes after \texttt{ac\_start} returns; a codelet outside the selected subgraph does not execute in the epoch, so it has no effect at that point.

\par\vspace{8pt}
\noindent\begin{minipage}{\columnwidth}
\centering
\includegraphics[width=\columnwidth]{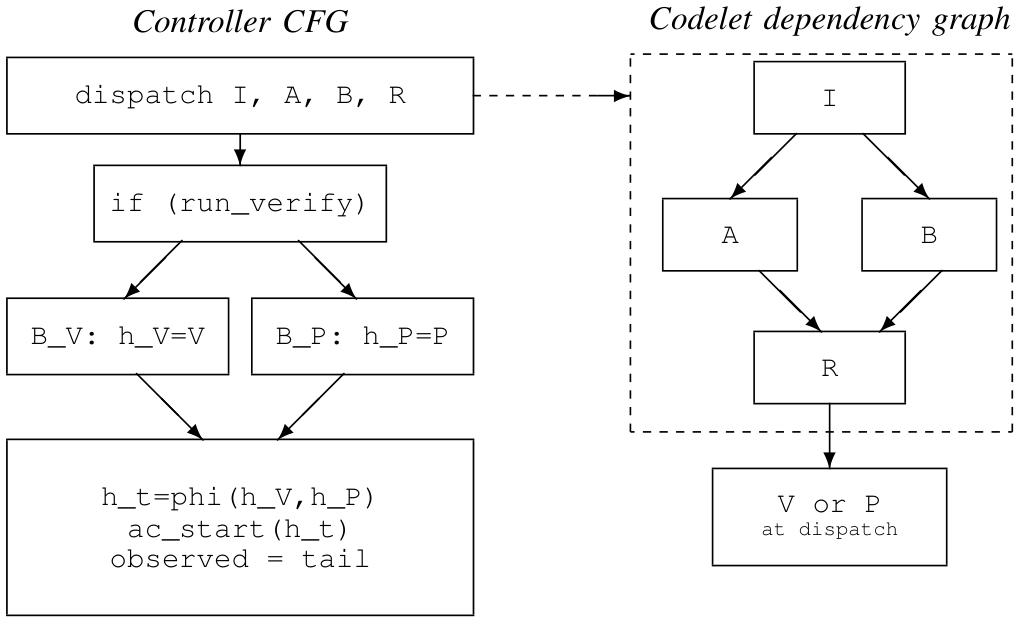}
\par\makeatletter
\refstepcounter{figure}\@makecaption{Fig. \thefigure}{A safe conditional-diamond epoch: the controller CFG (left) and the codelet dependency graph it builds (right). The initial dispatch box abbreviates four \texttt{ac\_core\_v} calls, and the dashed enclosure identifies the four graph nodes those calls create. \texttt{ac\_start} joins the selected terminal path before the synchronous consumer observes tail.}
\makeatother
\end{minipage}
\par\vspace{8pt}

Figure 3 shows the conditional-diamond epoch of Listing 2 in these terms. Dispatch order adds no edge from A to B: both are dispatched with I as their sole predecessor. The join sits after the branch merge, post-dominating both optional dispatches and dominating the synchronous consumer, and its selected handler covers the path from initialize through the selected terminal codelet. In the source, terminal holds the \texttt{ac\_dep} returned on the taken branch; in SSA form this is a CFG merge, hterminal = $\phi$(hV ,hP), selecting the existing handler from that branch rather than creating a new graph node.

\textbf{Loops and epoch scope.} A controller loop can construct a larger dependency graph even when its body is small. Listing 7 uses \texttt{last\_dep} to connect an initial c1 and a sequence of dependency diamonds: sibling c2 and c3 codelets feed one c4 codelet in every iteration.

\begin{lstlisting}[float=tb,caption={A loop-carried dependence handler builds a big dependency graph.}]
// c1, c2, c3, and c4 are __codelet__ functions.
ac_dep last_dep, c1_dep, c2_dep, c3_dep, c4_dep;

c1_dep = ac_core_v(0, 0, 0, c1, 0);
last_dep = c1_dep;
for (int i = start_tile; i <= end_tile; ++i) {
  c2_dep = ac_core_v(last_dep, 0, 0, c2, 0);
  c3_dep = ac_core_v(last_dep, 0, 0, c3, 0);
  c4_dep = ac_core_v(c2_dep, c3_dep, 0, c4, 0);
  last_dep = c4_dep;
}
ac_start(last_dep, 0, 0);
\end{lstlisting}

\par\vspace{8pt}
\noindent\begin{minipage}{\columnwidth}
\centering
\includegraphics[width=\columnwidth]{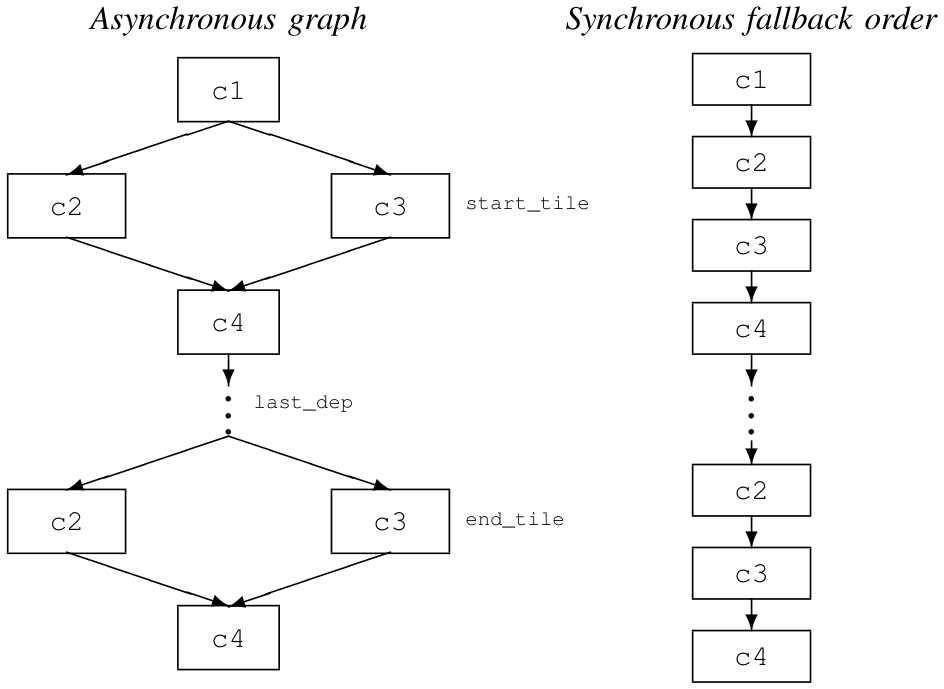}
\par\makeatletter
\refstepcounter{figure}\@makecaption{Fig. \thefigure}{Asynchronous and synchronous execution of the loop in Listing 7. The graph at left permits sibling c2 and c3 codelets to become ready together; c4 depends on both and becomes the next last\_dep. The fallback at right selects one legal sequential order of the same dependency graph.}
\makeatother
\end{minipage}
\par\vspace{8pt}

Figure 4 contrasts the dependency graph constructed by the controller's tile loop with a synchronous fallback order. The \texttt{c1\_dep} handler initializes \texttt{last\_dep}; in each loop iteration, \texttt{c2\_dep} and \texttt{c3\_dep} both depend on \texttt{last\_dep}. The \texttt{c4\_dep} dispatch names both of these sibling handlers as predecessors, making c4 the fan-in of the diamond. Assigning \texttt{last\_dep}=\texttt{c4\_dep} makes the next iteration depend on the preceding one. The final \texttt{last\_dep} therefore covers the complete graph, and \texttt{ac\_start(last\_dep,0,0)} joins it. In the compiler's SSA form, the loop header contains a loop-carried $\phi$ whose incoming values are \texttt{c1\_dep} and the preceding iteration's \texttt{c4\_dep}. If iterations are intended to be independent across tiles, the controller must not carry one \texttt{last\_dep} through the loop, because that chain makes each iteration depend on the preceding one. The controller must instead retain each iteration's terminal handler, or accumulate the handlers through an intermediate node as in Listing 4, so that the join after the loop covers every iteration. In either case, a join after the loop is valid only if it covers the required work from every executed iteration and post-dominates the paths leaving the loop's epoch.

The upper and lower diamonds in Figure 4 correspond to the \texttt{start\_tile} and \texttt{end\_tile} iterations, respectively. In the fallback order at right, sibling c2 executes before c3 although the graph has no edge between them: one legal topological order, a deterministic linearization that adds no dependency.

Compiler support can diagnose simple control-flow and coverage violations. For example, it can report an \texttt{ac\_dep} used after a branch that did not assign it, a dispatch path that reaches a synchronous consumer or exits its epoch without the required \texttt{ac\_start}, or a join with no known dependency path to a required producer. It can also catch simple cases where the address of a local object is passed to a codelet that may outlive that object. Of these, the current prototype performs only the first check, through the stock uninitialized-use analysis; the rest are requirements on compiler support, not diagnostics AMPCC reports today. Appendix C gives a negative test for each of the four rules: the first is diagnosed in exactly this way, and the other three compile without a diagnostic and exhibit the excluded behavior at run time.

\vspace{8pt}
\noindent\begin{minipage}{\columnwidth}
\begin{lstlisting}[caption={Negative example: runtime handler selection prevents static proof that the join has an initialized dependence handler. Here i and j are runtime values in \{0,1\}.}]
ac_dep h[2];
h[i] = ac_core_v(0, 0, 0, produce, result, 0, 7);
ac_start(h[j], 0, 0); // valid only when i == j
\end{lstlisting}
\end{minipage}
\par
\vspace{8pt}

Dynamic dependency-graph construction can also make which handler is selected a runtime fact rather than a property of the controller CFG. In Listing 8, i and j are runtime values in \{0,1\}, and the listed assignment is the only definition of an element of h. The join is valid only when i == j. Although \texttt{ac\_dep} is explicit and typed, a compiler cannot establish that relationship from the CFG and SSA form alone. It must conservatively reject the case, require an explicit invariant or merge, or use a runtime validity check; static compilation cannot guarantee that the dynamically selected handler is initialized.

The compiler also cannot infer all application-level memory dependencies from pointers; alias analysis, annotations, and dynamic race checking remain useful. The runtime should expose a graph trace so users can compare constructed dependency graphs with the intended dependency graph. Appendix B shows such a dump for the Jacobi example (Figure 5).

\section{Multi-Controller Collectives}
The basic model constructs each graph epoch with a single controller. This section extends it to a group of controllers, without changing the codelet function or its typed dispatch interface. Within a device program, the compiler-defined global variable \texttt{ac\_thread\_id} holds the identifier of the controller executing the control code, and a collective operation selects its participating controllers by (thread\_start\_id, thread\_range, stride). Every member of the selected group must reach compatible collective calls in the same controller program order. The full interface, including \texttt{ac\_thread\_id} and the two collective operations, is summarized in Table I.

\texttt{ac\_n2one}(h, start, range, stride) converges the dependence handler h from every participating controller: the handler it returns is ready only after the participating predecessor work has completed. \texttt{ac\_one2n}(h, start, range, stride) takes a handler produced in this way and makes its completion available again to every member of the same group. A controller can therefore dispatch local work, converge the resulting handlers, redistribute the collective completion, and dispatch the next phase with the returned handler as a predecessor. A phase sequence ends as in the basic model, with \texttt{ac\_start} joining the selected handler back to synchronous controller execution.

The extension retains the one-source property: the same source runs in both execution modes. In graph-enabled execution, the graph execution engine represents the collective dependencies directly, which requires the execution substrate to signal dependence-handler completion across controllers. In the prototype synchronous fallback used here, each \texttt{ac\_core\_v} invocation executes inline in its controller, and \texttt{ac\_n2one} and \texttt{ac\_one2n} lower to controller barriers.  Appendix D gives a four-controller example in both modes: the four controllers first converge their produce codelets, release their observe codelets, and then converge and release the observers before \texttt{ac\_start}.

The participating group is chosen by each call, not fixed for the program. A controller program can therefore converge one subset of controllers, release it, and converge a different subset in a later phase. Composing the collective calls with typed codelet dispatches, and branching on \texttt{ac\_thread\_id}, lets the same source construct multi-stage and more complex multi-controller dependency graphs, with the compatible-collective rule holding for every participating group. Figure 7 in Appendix E shows the dependency graph dumped by the ACAI runtime for a 16-controller program that merges in two levels: in the first phase, four disjoint groups of four controllers converge and are released independently, at the sync nodes of the groups; in the second phase, all sixteen controllers converge at a single sync node and are released into a final phase. The example is built from the collective calls alone, and group membership changes from phase to phase, while each controller's dispatches remain its own.

\section{Implementation And Platform Requirements}
 The AMPCC prototype implements ACAI as follows:

\begin{itemize}
\item a front end that recognizes function states, rejects direct codelet calls, and checks dispatch/codelet signatures;
\item lowering that emits a stable entry wrapper, ABI-correct buffers, and a device-callable internal dispatch;
\item device linking and registration that preserve codelet symbols across translation units and isolate host/device symbols;
\item a runtime for dependence-handler allocation, predecessor tracking, ready-node scheduling, completion, buffers, errors, and fences at \texttt{ac\_start}; and
\item graph dumps, source-located traces, lifecycle checks, and synchronous execution as first-class debugging tools.
\end{itemize}
The asynchronous configuration runs on Ampere's dependency graph execution engine simulator. AMPCC compiles the source with -x acai, and the simulator retains the graph constructed by the controller's dispatches. It executes each codelet once the codelets named by its dependence handlers have completed.

The synchronous runs in the appendices are built with -DACAI\_SYNC and run against the local fallback emulator; in the prototype, this local fallback configuration combines the applicable synchronous realizations described in Section III.C. The dominance and coverage conditions of Section IV are requirements on well-formed programs; the prototype automates the signature and call-legality checks described above.

Each asynchronous dispatch places the codelet's packed parameter values in a heap-resident invocation context. The runtime memory manager owns this context after a successful dispatch and retains it until the codelet wrapper exits; a failed dispatch may release it immediately. Because variadic codelets can have contexts with different sizes and alignment requirements, allocating every context from a general-purpose heap can incur overhead and fragment the runtime heap. A garbage collector, size-segregated free lists, per-controller pools, or epoch-safe arenas can reduce this cost, provided that the manager reclaims a context only after completion and preserves single-release ownership. A compacting collector must either update runtime references safely or pin a context while its codelet executes. The compiler-generated marshalling and runtime memory manager own only the invocation context; neither extends the lifetime of a pointee (Section III.B). The Result *result argument in Listing 2, for example, must refer to storage that remains valid through \texttt{ac\_start(terminal, 0, 0)} and its subsequent synchronous use.

Graph execution support is a prerequisite for asynchronous codelet execution. The \texttt{ac\_core\_v} calls describe a dynamic graph, but a graph execution engine must retain its nodes and edges, record predecessor completion, and schedule a codelet only after the codelets named by all of its dependence handlers have completed. This enforces the dependencies expressed by \texttt{ac\_core\_v}. Software alone is sufficient for correctness; a synchronous fallback can interpret the graph serially, without asynchronous overlap. Asynchronous overlap is therefore a performance property of the engine, not a correctness requirement of the model.

\section{Comparison And Related Work}
Table III positions codelets against adjacent approaches. The position is a conjunction of four properties: a dependency graph constructed dynamically on the device; dependencies expressed as typed dependence handlers returned by dispatch; an explicit controller-local join selected by a handler; and one unmodified source that executes either as that graph or as a dependence-preserving synchronous fallback. ACAI codelets are the only entry that combines all four.

The name codelet is shared with an earlier program execution model. The Codelet Model of Zuckerman et al. \cite{ref16} is a fine-grained, dataflow-inspired execution model for manycore and exascale machines, realized by the DARTS runtime \cite{ref17}. In that model, a codelet is a collection of machine instructions that the runtime schedules atomically, as a nonpreemptive unit, once its dependences have been satisfied. The overlap with ACAI codelets is the granularity of the unit and dependence-driven scheduling, and it ends there. A codelet there is a runtime-level work unit for a homogeneous manycore processor, not a function kind in a programming language: it has no compiler-checked typed prototype, no compiler marshalling of its arguments across an asynchronous boundary, and no synchronous execution of the same source. It therefore does not appear as a row in Table III.

\begin{table*}[!t]
\centering
\caption{Programming-Model Comparison For Dynamic Device Graph Construction And Same-Source Execution.}
\footnotesize
\begin{tabularx}{\textwidth}{@{}>{\hsize=0.92\hsize\raggedright\arraybackslash}X>{\hsize=1.02\hsize\raggedright\arraybackslash}X>{\hsize=0.98\hsize\raggedright\arraybackslash}X>{\hsize=1.0\hsize\raggedright\arraybackslash}X>{\hsize=1.08\hsize\raggedright\arraybackslash}X@{}}
\toprule
Model & Dynamic device graph & Dependencies as handler values & Controller-local join & One source for async and sync \\
\midrule
ACAI codelets & Yes, built dynamically per epoch & Yes: \texttt{ac\_core\_v} returns handlers & Yes: \texttt{ac\_start}, selected by a handler & Yes: any valid topological order; prototype: construction order \\
\midrule
OpenCL 2.0 device-side enqueue [18] & Yes: device queues plus event wait lists & Partly: \texttt{clk\_event\_t} queue events, not typed handlers & No: parent completion; device events & No \\
\midrule
CUDA Dynamic Parallelism [24] & No: tree of child grids & No: launch nesting, device streams & No: no device-side wait; implicit at grid exit or \texttt{cudaStreamTailLaunch} & No \\
\midrule
CUDA Graphs, device launch [25] & No: topology fixed at instantiation; device launch replays a prebuilt graph & No: edges fixed at graph construction & No: graph completion; fire-and-forget and tail launch & No \\
\midrule
CUDA streams/events [13] & No & No: stream order, events & No: host stream or device sync & Partly: \texttt{CUDA\_LAUNCH\_BLOCKING}, but no graph reference order \\
\midrule
SYCL queues [22] & No & Partly: queue event values, not typed handlers & No: event or queue wait & Partly: in-order queues serialize work, but submission remains async \\
\midrule
Cilk / OpenCilk [19], [20] & No: structured fork-join (CPU) & No: spawn/sync; no programmer-held handles & Yes: sync, function-scoped (structured) & Yes: direct-call serial form \\
\midrule
Tapir [21] & No: structured fork-join within a function & No: detach/reattach in LLVM IR & Yes: sync within the enclosing function (structured) & Yes: detach and sync elide to serial execution \\
\midrule
OpenMP tasks / OmpSs [7], [26] & No & No: depend clauses & Yes: taskwait, taskgroup & Yes: directives may be ignored \\
\midrule
C++ std::execution [28] & Not specified by the standard & No: sender composition & No: sync\_wait & Partly: a single-threaded scheduler can serialize execution \\
\bottomrule
\end{tabularx}
\end{table*}

OpenCL 2.0 device-side enqueue \cite{ref18} is the closest on the first property. A work-item enqueues blocks to a device command queue and orders the enqueued work with clk\_event\_t wait lists, so device-side work creation and dynamic event dependencies are both present. It differs on the other three properties. Its dependencies are event values managed through a queue and block API rather than handlers of a typed \texttt{\_\_codelet\_\_} function state; its synchronization is parent completion and device events, with no controller-local join selected by a handler; and it defines no selectable same-source synchronous execution of the enqueued graph.

CUDA Dynamic Parallelism \cite{ref24} creates work on the device, but organizes it as a tree of child grids ordered by launch nesting. Since CUDA 12, a parent grid cannot wait on its children from device code at all: the device-side \texttt{cudaDeviceSynchronize} of the original model was removed, completion is implicit at grid exit, and work that must follow the children is launched as a continuation into the \texttt{cudaStreamTailLaunch} stream rather than joined through a handle. The dependency structure is therefore the launch tree, ordered by nesting, streams, and events, rather than a graph constructed from explicit predecessor handlers.

CUDA Graphs \cite{ref25} separate graph construction from graph launch. A graph is captured or constructed explicitly on the host, instantiated once, and replayed by a single launch; since CUDA 12.0, a kernel may also launch an instantiated graph from the device, either fire-and-forget or as a tail launch ordered after the launching graph. The launched graph is nevertheless fixed. Its nodes and edges are determined at instantiation, it cannot be extended or modified on the device, and the device-side decision is limited to which prebuilt graph to launch. Device graph launch thus replays a graph under device control; it does not construct one.

CUDA streams and events \cite{ref13} and SYCL queues \cite{ref22,ref23} place work creation on the host. Streams order work by stream order and events, and remain appropriate for host-controlled transfers, libraries, and coarse pipelines. The \texttt{CUDA\_LAUNCH\_BLOCKING} environment variable gives a limited synchronous execution, but there is no device-side graph and no graph reference order, hence the Partly entry. SYCL expresses dependencies with events and accessors, and an in-order queue serializes submitted work, but submission remains host-side and asynchronous, also Partly. Codelets are complementary to both when a launched device program discovers and schedules work without host round trips.

Cilk and OpenCilk \cite{ref19,ref20} are the closest precedent on the third property. Serial elision executes the same source as ordinary direct calls, so the one source column is Yes. The parallelism, however, is structured spawn and sync over a series-parallel graph executed by CPU workers. There are no programmer-held handles and no dynamically constructed graph, and sync is function-scoped and structured, whereas \texttt{ac\_start} is an unstructured join selected by a handler, with its placement governed by the dominance discipline of Section IV.

At the compiler-IR level, Tapir \cite{ref21} embeds structured fork-join parallelism in LLVM through detach, reattach, and sync operations. It is a useful precedent for representing asynchronous parallel control within a CFG. The parallelism it represents remains structured: a sync joins the work detached within its enclosing function. In ACAI, the graph is constructed at run time, its edges are handler values carried by the controller's CFG, and the join is selected by a handler rather than fixed by lexical structure.

OpenMP tasks and OmpSs \cite{ref7,ref26} express dependencies with depend clauses and join with taskwait or taskgroup. Because the directives may be ignored, the same source also executes serially, so the one source column is Yes. Work creation rests with CPU threads and offload is host-initiated, so there is no device-side graph. Related OmpSs work studies compiler discovery of task dependencies written within ordinary C/C++ control flow \cite{ref27}.

C++ std::execution \cite{ref28} composes asynchronous operations through senders and schedulers that any agent may hold. A single-threaded scheduler can serialize execution, hence the Partly entry, but the standard does not prescribe device-side construction of a dynamic dependency graph; GPU dataflow scheduling and reusable, data-centric task-graph representations \cite{ref29,ref30,ref31,ref32,ref33} construct such graphs only at the runtime or framework level. ACAI codelets instead integrate that conjunction directly into a CUDA-like language.

\section{Limitations And Future Work}
The current model deliberately treats each graph epoch as a simple region constructed and joined by one controller thread. The collective operations of Section V move dependence handlers between controllers only at group convergence and redistribution points; \texttt{ac\_start} itself specifies no interaction between controller threads, and no other transfer of \texttt{ac\_dep} values between them is defined. The collectives are group-scoped rather than a device-wide join, so no controller waits for work outside the groups it joins. A complete multi-controller contract is still missing: it would need memory-visibility and ordering rules for data shared between controllers, and a generalization of the well-formedness rules of Section IV, before applications can reason about progress and deadlock freedom when multiple controllers construct graph epochs concurrently.

The model also prohibits nested codelets: a codelet body cannot dispatch another codelet. This restriction keeps graph construction, completion, and ownership of the invocation context straightforward, but it rules out dynamically hierarchical graphs. A future extension could support scoped child epochs, propagation of dependence handlers to a parent epoch, and an explicit parent--child join. Such an extension would need to preserve the existing lifetime and non-cyclic-dependence guarantees.

Argument transfer requires a stable ABI across compiler versions and device images. The model therefore needs precise rules for parameter layout, alignment, pointer provenance, exceptions, and non-trivial C++ objects. It must also define the semantics of cancellation, failure propagation, and scheduling priorities. These details are essential before the model can support long-lived production software across independently compiled components.

Finally, optional region, effect, or ownership annotations could help the compiler infer safe dependence edges without hiding the explicit graph from the programmer. Richer diagnostics could then identify the source location of a dominance violation, display the relevant control-flow path, and relate that path to the constructed codelet dependency graph.

\section{Conclusion}
Conventional CUDA-like programming commonly places asynchronous control in host-managed streams, events, and queues. This paper has presented codelets, a one-source extension in which device control code constructs asynchronous work directly. A controller dispatches typed \texttt{\_\_codelet\_\_} functions through \texttt{ac\_core\_v} and receives a dependence handler for each dispatched node; \texttt{ac\_start} rejoins the constructed graph to synchronous control flow at a selected handler. At the center of the model is the handler: an ordinary SSA value in the controller's control-flow graph whose def-use chains are the edges of the dependency graph. The model uses a single dominance and post-dominance discipline, applied to both graphs, to state when handlers are defined, when an epoch is closed, and when synchronous code may observe graph-produced data.

For well-formed, data-race-free epochs, the same source can also execute synchronously: the fallback selects a topological order of the constructed graph and preserves the result observed after \texttt{ac\_start}. The ACAI research prototype demonstrates this property functionally through the conditional-diamond and loop-based examples, without making performance claims. A launched device program can therefore discover and schedule work at run time without host round trips. Supporting nested codelet epochs, defining \texttt{ac\_start} scope and visibility under concurrent controllers, and diagnosing control-flow violations against the constructed graph remain future work.

\appendices
\section{Same-Source Execution-Order Test}
Listing 9 is a compact ordering test that is accepted by the AMPCC front end with -x acai. The host launch uses the standard CUDA-style kernel syntax. Codelets slow and fast have no graph edge between them; the fan-in codelet join depends on both. The body of order\_demo is identical for asynchronous graph execution and synchronous fallback. The synchronous runs are built with -DACAI\_SYNC, under which each dispatch executes its codelet directly, and run against the local fallback emulator with AMPERE\_USE\_Q unset.

The two modes intentionally produce different controller/codelet execution interleavings. The controller statement D lies after graph construction but before the explicit join. In asynchronous execution, construction records the graph without executing it, so D runs before any codelet; \texttt{ac\_start} then triggers the graph, yielding the observed trace D,A,B,J,C sum=42 in Listing 10. Synchronous execution instead directly executes each \texttt{ac\_core\_v} dispatch before continuing the controller, yielding A,B,J,D,C sum=42. The local State object remains live through \texttt{ac\_start}, satisfying the pointee-lifetime requirement for all three codelets. The source itself is not mode-specific: the same file is compiled in both configurations.

\vspace{8pt}
\begin{lstlisting}[caption={Complete same-source ordering test.}]
#include <acai.h>

typedef struct {
  int left;
  int right;
  int sum;
} State;

__codelet__ static void slow(State *state) {
  state->left = 7;
  for (volatile int i = 0; i < 1000000; ++i) {}
  printf("A\n");
}

__codelet__ static void fast(State *state) {
  state->right = 35;
  printf("B\n");
}

__codelet__ static void join(State *state) {
  state->sum = state->left + state->right;
  printf("J\n");
}

__global__ static void order_demo(void) {
  State state = {0};
  ac_dep a = ac_core_v(0, 0, 0, slow, &state);
  ac_dep b = ac_core_v(0, 0, 0, fast, &state);
  ac_dep j = ac_core_v(a, b, 0, join, &state);
  printf("D\n");  /* Before the join. */
  ac_start(j, 0, 0);
  printf("C sum=%d\n", state.sum);  /* After the join. */
}

int main(void) {
  order_demo<<<1>>>();
#if __ACAI__
  sleep(1);
  ACAI_ERROR_CHECK(acaiDeviceReset());
#endif
  return 0;
}
\end{lstlisting}
\vspace{8pt}

The different traces do not change the semantics of the codelet dependency graph. In both modes, J requires A and B, and \texttt{ac\_start} completes that graph work before the controller prints C sum=42. Thus, asynchronous execution and synchronous fallback use different legal schedules but preserve the same post-join result. The \texttt{printf} calls in Listing 9 serve only as order markers that make the two schedules visible. Output order is not part of the preserved result: for codelets that the graph leaves unordered, the model does not guarantee the order of I/O or other externally visible effects, which may differ between modes just as the interleaving of serial and parallel execution of the same program may differ. What is preserved is the state observed by synchronous code after the join. The example is a semantic consistency demonstration, not a performance claim.

\vspace{8pt}
\begin{lstlisting}[caption={Raw command transcript for the same source in asynchronous and synchronous configurations.}]
$ cc=$AMPCC_PATH/bin/clang
$ src=tiny_printf_order.c
$ $cc -x acai $src -o tiny_async_debug
$ AMPERE_USE_Q=1 ACAI_DEBUG=1 ./tiny_async_debug
Server started successfully. Listening on: localhost:35043
D
A
B
J
C sum=42
[Device] Successfully connected to localhost:35043 (aa01-j)

$ env -u AMPERE_USE_Q $cc -DACAI_SYNC -x acai $src -o tiny_sync
$ RPC_PORT=50181 env -u AMPERE_USE_Q ./tiny_sync
Server started successfully. Listening on: localhost:50181
A
B
J
D
C sum=42
[Device] Successfully connected to localhost:50181 (aa01-emu)
\end{lstlisting}
\vspace{8pt}

Listing 11 gives raw ACAI\_DEBUG=1 stdout; addresses and output order are run-specific.

\begin{lstlisting}[caption={Complete raw debug stdout for the asynchronous ordering test.}]
$ AMPERE_USE_Q=1 ACAI_DEBUG=1 ./tiny_async_debug
[Device] loading libacaiac.so
[Device] loaded libacaiac.so: 0x3e01a6b0
[Device] resolved __ac_gen_threads=0xef9343855d30
[Device] resolved __ac_init=0xef934385570c
[Device] resolved __ac_exit=0xef9343855cf8
[Device] resolved j_init=0xef93438216a8
[Device] resolved j_terminate=0xef93438216ac
[Device] calling j_init
[Device] j_init returned 0
[Device] geometry: aicl=4 slices/aicl=8 tiles/slice=4
[Device] geometry: cores/tile=3 aice/tile=1 dma/tile=1
[Device] memory: total_tram=17179869184 tmem/tile=8388608
[Device] memory: tmem_stride=33554432
[Device] memory bases: tram=0x18000000000 tmem=0x10180000000
[Device] calling __ac_init
[Device] __ac_init complete
Server started successfully. Listening on: localhost:35043

[SERVER] Received DeviceInfo request
Loading the image: /tmp/acai-kernel.so.eJV80c

[SERVER] Received malloc request
> in devMalloc(): /home/amptest/
acai-runtime-debug.iSJ6CG/rpc/virtual_device.cpp:166
Launching a kernel _ZL10order_demov from handle 0xef9334004790
  (kernel_args=0x18000000000, thread_count=1)
Found the symbol of __entry___ZL10order_demov: 0xef93407c3810
D
A
B
J
C sum=42
[Device] Successfully connected to localhost:35043 (aa01-j)
> in setCurrentDevice(): /vex/src/acai-runtime/src_rpc/context.cpp:55
> in extractFatBinary(): /vex/src/acai-runtime/src_rpc/binary.cpp:191
   Extracted ELF file from fatbin, size: 25104 bytes.
   Temp kernel image file: /tmp/acai-kernel.so.eJV80c
> in setCurrentDevice(): /vex/src/acai-runtime/src_rpc/context.cpp:55
> in runInitKernels(): /vex/src/acai-runtime/src_rpc/program.cpp:45
> in submitKernel(): /vex/src/acai-runtime/src_rpc/device.cpp:74
    Launching a kernel by a thread:
      name=_ZL10order_demov, thread_count=1, handle=0xef9334004790, args=0x18000000000
[Device] child process 66 terminated
\end{lstlisting}

\section{Jacobi Iteration Across Graph Epochs}
Listing 12 is a workload-shaped test: a one-dimensional Jacobi iteration, in which each new value is the average of its two neighbours from the previous iteration, so the segments of one sweep read only old values and are independent of each other. Each of the three iterations is one graph epoch: four segment sweeps, a fan-in through an empty \texttt{nop} codelet as in Listing 4, and a \texttt{reduce} codelet that computes the maximum change \texttt{delta}. The controller selects \texttt{reduce} with \texttt{ac\_start}, which joins its transitive predecessors; the result is printed only after that join, so the controller's read of the new values is ordered after every sweep under Rule 3. The body of \texttt{jacobi} is identical for asynchronous graph execution and synchronous fallback, and the synchronous runs use the same -DACAI\_SYNC fallback as Appendix A.

\vspace{8pt}
\begin{lstlisting}[caption={Complete Jacobi test: three graph epochs, one per iteration.}]
/*
 * jacobi_epochs.c -- workload-shaped same-source test
 * for the Codelets paper: a 1-D Jacobi iteration,
 * one graph epoch per iteration.
 */
#include <acai.h>

#define N 10   /* grid points, including both fixed boundaries */
#define SEG 4  /* segments per sweep; 2 interior points each   */
#define ITER 3

typedef struct {
  int u[2][N];
  int cur;
  int delta;
} State;

__codelet__ static void nop(void) { }

__codelet__ static void sweep(State *state, int seg) {
  int cur = state->cur, nxt = cur ^ 1;
  if (seg == 0) /* delay loop */
    for (volatile int i = 0; i < 1000000; ++i) {}
  for (int k = 0; k < 2; ++k) {
    int i = seg * 2 + 1 + k;
    state->u[nxt][i] = (state->u[cur][i - 1] + state->u[cur][i + 1]) / 2;
  }
  printf("S%d\n", seg);
}

__codelet__ static void reduce(State *state) {
  int cur = state->cur, nxt = cur ^ 1, d = 0;
  for (int i = 1; i < N - 1; ++i) {
    int diff = state->u[nxt][i] - state->u[cur][i];
    if (diff < 0) diff = -diff;
    if (diff > d) d = diff;
  }
  state->delta = d;
  printf("R\n");
}

__global__ static void jacobi(void) {
  State state = {0};
  state.u[0][N - 1] = state.u[1][N - 1] = 100;
  for (int it = 0; it < ITER; ++it) {
    ac_dep s[SEG];
    for (int g = 0; g < SEG; ++g)
      s[g] = ac_core_v(0, 0, 0, sweep, &state, g);
    ac_dep t = ac_core_v(s[0], s[1], s[2], nop);
    ac_dep r = ac_core_v(t, s[3], 0, reduce, &state);
    printf("it%d dispatched\n", it); /* after construction */
    ac_start(r, 0, 0);
    printf("it%d:", it);             /* after the join */
    for (int i = 1; i < N - 1; ++i)
      printf(" %d", state.u[state.cur ^ 1][i]);
    printf(" delta=%d\n", state.delta);
    state.cur ^= 1;
  }
}

int main(void) {
  jacobi<<<1>>>();
#if __ACAI__
  sleep(1);
  ACAI_ERROR_CHECK(acaiDeviceReset());
#endif
  return 0;
}
\end{lstlisting}
\vspace{8pt}

The two modes produce the same result lines and different traces. In asynchronous execution, dispatch only records the graph, so the controller's ``it dispatched'' line prints before any sweep marker; in synchronous fallback each dispatch executes immediately, so the sweep and reduce markers print first and ``it dispatched'' follows them. The result lines are identical in both modes (Listing 13): after three iterations the interior values are 0 0 0 0 0 12 25 62 with delta 12, matching hand calculation. The traces cannot show the sweeps' independence: the current ACAI graph executor executes codelets in insertion order by default, so the asynchronous markers also print in dispatch order and this test cannot expose out-of-order scheduling. The independence is a property of the graph, not of the trace: the dump in Figure 5 shows the four sweeps with no ordering edges between them. What the traces do establish is the preserved result: identical post-join state in both modes.

\vspace{8pt}
\begin{lstlisting}[caption={Raw command transcript for the Jacobi test in asynchronous and synchronous configurations. Ports are run-specific.}]
$ cc=$AMPCC_PATH/bin/clang
$ src=jacobi_epochs.c
$ $cc -x acai $src -o jacobi_async
$ AMPERE_USE_Q=1 ./jacobi_async
Server started successfully. Listening on: localhost:34999
it0 dispatched
S0
S1
S2
S3
R
it0: 0 0 0 0 0 0 0 50 delta=50
it1 dispatched
S0
S1
S2
S3
R
it1: 0 0 0 0 0 0 25 50 delta=25
it2 dispatched
S0
S1
S2
S3
R
it2: 0 0 0 0 0 12 25 62 delta=12
[Device] Successfully connected to localhost:34999 (aa01-j)

$ env -u AMPERE_USE_Q $cc -DACAI_SYNC -x acai $src -o jacobi_sync
$ RPC_PORT=50182 env -u AMPERE_USE_Q ./jacobi_sync
Server started successfully. Listening on: localhost:50182
S0
S1
S2
S3
R
it0 dispatched
it0: 0 0 0 0 0 0 0 50 delta=50
S0
S1
S2
S3
R
it1 dispatched
it1: 0 0 0 0 0 0 25 50 delta=25
S0
S1
S2
S3
R
it2 dispatched
it2: 0 0 0 0 0 12 25 62 delta=12
[Device] Successfully connected to localhost:50182 (aa01-emu)
\end{lstlisting}
\vspace{8pt}

Beyond the ordering contrast of Appendix A, this test exercises three properties the earlier test does not. First, fan-in beyond three predecessors: three sweeps converge through the intermediate nop and the fourth reaches reduce directly, the Listing 4 construction. Second, repeated epochs: the same graph shape is built and joined three times with the state carried across epochs by flipping \texttt{cur}, so one source describes a sequence of joins rather than a single one. Third, a computed join result: \texttt{delta} is produced by a codelet and consumed by synchronous code after \texttt{ac\_start}, showing that the join carries data visibility, not only completion.

The dependency graph dump in Figure 5 shows the three epochs of Listing 12. Each epoch appears as a start node, the epoch's codelets, and a stop node after \texttt{reduce}, the node \texttt{ac\_start} selects. The start node fans out to the four sweeps, and the sweeps have no edges among themselves, so the graph leaves them mutually unordered: any schedule that respects the drawn edges is legal. Three sweeps point into \texttt{nop}, the Listing 4 fan-in, and the fourth points directly to \texttt{reduce}, so \texttt{reduce} has two predecessors and its completion implies all four sweeps. The only edges between epochs run from one stop node to the next start node: the epochs are serialized by the controller's construction and joins, not by edges between codelets of different epochs. The node labels pair the kernel index with the iteration, so 0\_0, 0\_1, and 0\_2 are the same kernel's three iterations.

\begin{figure}[!t]
\centering
\includegraphics[width=0.45\columnwidth]{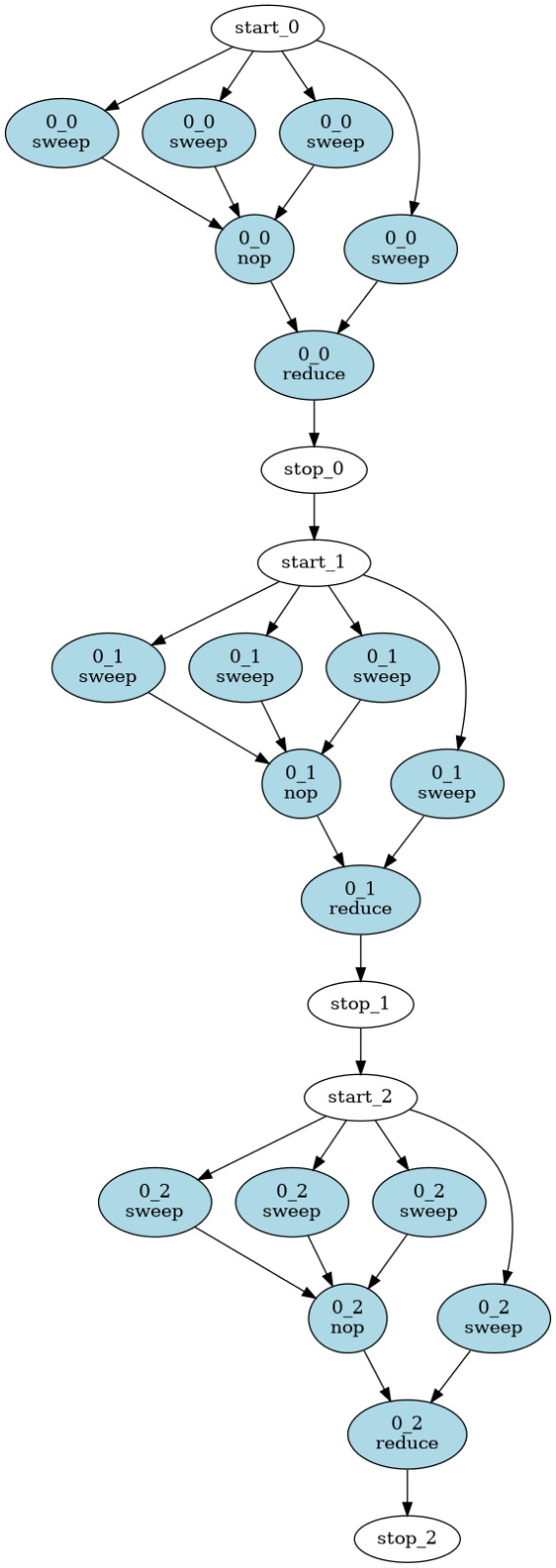}
\caption{Dependency graph of the Jacobi test (Listing 12), dumped by the ACAI runtime. In each epoch the four sweeps have no ordering edges between them; three fan in through nop, and all four reach reduce.}
\end{figure}

\section{Negative Tests For The Well-Formedness Rules}
Listing 14 collects a negative test for each of the four well-formedness rules of Section IV, in one source file, with the violation selected at compile time by -DBAD\_RULE. Each test is built in both configurations: under the synchronous fallback each dispatch executes immediately, which masks the violations of Rules 2--4. The Rule 1 test is a compile-time case, rejected by the compiler's existing uninitialized-use analysis, in both configurations. The other three compile without diagnostics; their violations appear only in what the asynchronous runs do and do not print (Listing 15).

\vspace{8pt}
\begin{lstlisting}[caption={Negative tests for the four well-formedness rules, one violation per -DBAD\_RULE selection.}]
#include <acai.h>
__codelet__ static void write_value(int *out, int value) {
  *out = value;
  printf("C(%d)\n", value);
}

__codelet__ static void twice_input(int *out, int *in) {
  *out = 2 * *in;
  printf("C(in=%d)\n", *in);
}

__global__ static void verify_rules(void) {
#if BAD_RULE == 1
  /*
   * Rule 1 -- Defined handlers: a compile-fail case.
   * The volatile condition keeps the analysis from
   * treating one branch as unreachable.
   */
  volatile int cond = 1;
  int value = 0;
  ac_dep h;
  if (cond)
    h = ac_core_v(0, 0, 0, write_value, &value, 42);
  ac_start(h, 0, 0);  /* h is undefined when cond is false. */

#elif BAD_RULE == 2
  /*
   * Rule 2 -- Closed required work: the epoch ends
   * without ac_start(work), so the dispatched codelet
   * is never requested.
   */
  int value = 0;
  ac_dep work = ac_core_v(0, 0, 0, write_value, &value, 42);
  (void)work;
  printf("FAIL Rule 2: epoch ends without "
         "ac_start(work); C(42) must not run\n");

#elif BAD_RULE == 3
  /*
   * Rule 3 -- Safe synchronous observation: the read
   * is before ac_start, not dominated by the join.
   */
  int value = 0;
  ac_dep h = ac_core_v(0, 0, 0, write_value, &value, 42);
  int observed_before_join = value;
  ac_start(h, 0, 0);
  printf("FAIL Rule 3: before=%d after=%d; "
         "the pre-join read saw the stale value\n",
         observed_before_join, value);

#elif BAD_RULE == 4
  /*
   * Rule 4 -- Ordered controller accesses: 'in' is
   * published at dispatch; the controller must not
   * modify it before the join.
   */
  int in = 21;
  int out = 0;
  ac_dep h = ac_core_v(0, 0, 0, twice_input, &out, &in);
  in = 7;  /* violation: changes codelet input after dispatch */
  ac_start(h, 0, 0);
  printf("FAIL Rule 4: out=%d; ordered access "
         "requires 42\n", out);
#endif
}

int main(void) {
  verify_rules<<<1>>>();
  sleep(1);
  return 0;
}
\end{lstlisting}
\vspace{8pt}

The Rule 1 builds promote the uninitialized-use warning to an error with -Werror=uninitialized; the synchronous build's diagnostic is identical to the asynchronous one in Listing 15 and is not repeated there. The remaining builds use -Wuninitialized alone; none of them draws a diagnostic, and the asynchronous runs are the whole of the evidence against them.

\begin{lstlisting}[caption={Build and run transcript for the negative tests of Listing 14. Ports are run-specific.}]
$ cc=$AMPCC_PATH/bin/clang

$ $cc -x acai -DBAD_RULE=1 -Wuninitialized -Werror=uninitialized rules_negative.c -o rules_async_rule1
rules_negative.c:22:7: error: variable 'h' is used uninitialized whenever 'if' condition is false [-Werror,-Wsometimes-uninitialized]
   22 |   if (cond)
      |       ^~~~
rules_negative.c:24:12: note: uninitialized use occurs here
   24 |   ac_start(h, 0, 0);  /* h is undefined when cond is false. */
      |            ^
rules_negative.c:22:3: note: remove the 'if' if its condition is always true
   22 |   if (cond)
      |   ^~~~~~~~~
   23 |     h = ac_core_v(0, 0, 0, write_value, &value, 42);
rules_negative.c:21:11: note: initialize the variable 'h' to silence this warning
   21 |   ac_dep h;
      |           ^
      |            = 0
1 error generated when compiling for generic.

$ $cc -x acai -DBAD_RULE=2 -Wuninitialized rules_negative.c -o rules_async_rule2
$ AMPERE_USE_Q=1 ./rules_async_rule2
Server started successfully. Listening on: localhost:44475
FAIL Rule 2: epoch ends without ac_start(work); C(42) must not run

$ $cc -x acai -DBAD_RULE=3 -Wuninitialized rules_negative.c -o rules_async_rule3
$ AMPERE_USE_Q=1 ./rules_async_rule3
Server started successfully. Listening on: localhost:42375
C(42)
FAIL Rule 3: before=0 after=42; the pre-join read saw the stale value

$ $cc -x acai -DBAD_RULE=4 -Wuninitialized rules_negative.c -o rules_async_rule4
$ AMPERE_USE_Q=1 ./rules_async_rule4
Server started successfully. Listening on: localhost:52887
C(in=7)
FAIL Rule 4: out=14; ordered access requires 42

$ env -u AMPERE_USE_Q $cc -DACAI_SYNC -x acai -DBAD_RULE=2 -Wuninitialized rules_negative.c -o rules_sync_rule2
$ RPC_PORT=50183 env -u AMPERE_USE_Q ./rules_sync_rule2
Server started successfully. Listening on: localhost:50183
C(42)
FAIL Rule 2: epoch ends without ac_start(work); C(42) must not run

$ env -u AMPERE_USE_Q $cc -DACAI_SYNC -x acai -DBAD_RULE=3 -Wuninitialized rules_negative.c -o rules_sync_rule3
$ RPC_PORT=50184 env -u AMPERE_USE_Q ./rules_sync_rule3
Server started successfully. Listening on: localhost:50184
C(42)
FAIL Rule 3: before=42 after=42; the pre-join read saw the stale value

$ env -u AMPERE_USE_Q $cc -DACAI_SYNC -x acai -DBAD_RULE=4 -Wuninitialized rules_negative.c -o rules_sync_rule4
$ RPC_PORT=50185 env -u AMPERE_USE_Q ./rules_sync_rule4
Server started successfully. Listening on: localhost:50185
C(in=21)
FAIL Rule 4: out=42; ordered access requires 42
\end{lstlisting}

The outcomes match Section IV's account of what is checkable today. Rule 1 is caught by an analysis the stock compiler already performs, because a dependence handler is an ordinary variable whose assignments and uses that analysis already tracks. Rules 2--4 are not caught: the Rule 2 run never executes its dispatched codelet, the Rule 3 run's pre-join read returns the value from before dispatch, and the Rule 4 run's codelet consumes the input its controller rewrote after dispatch. The synchronous runs show the masking directly: the Rule 2 codelet executes and prints C(42), the Rule 3 read returns 42 before the join, and the Rule 4 codelet consumes the original input 21. The equivalence of Section III.C is promised only for well-formed programs, so the contrast is expected. The rules owe a violating program no guarantee; these runs show the failures that compliance excludes.

AMPCC currently performs no static checking of Rules 2--4. The rules bind the programmer instead: an asynchronous program is correct only when its epochs comply with them.

\section{Four-Controller Collective Example}
This appendix gives the four-controller example of Section V in full. Each controller produces the value controller + 1 into a shared array. The first \texttt{ac\_n2one} and \texttt{ac\_one2n} pair guarantees that all four values have been produced before any observe codelet sums the array. The second pair closes the observer phase before the final \texttt{ac\_start}. Listing 16 gives the source; Listing 17 gives the raw transcripts in both configurations. Figure 6 shows the dependency graph dumped by the runtime for this example.

\par\vspace{8pt}
\noindent\begin{minipage}{\columnwidth}
\centering
\includegraphics[width=0.45\columnwidth]{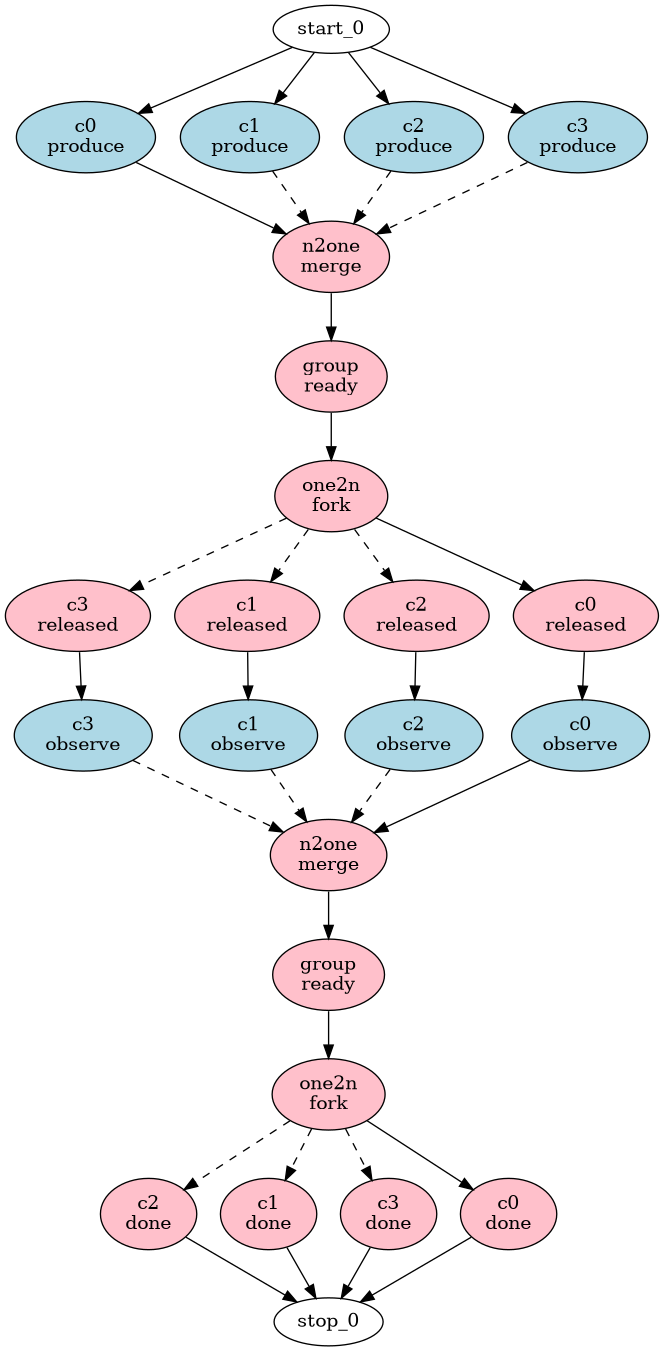}
\par\makeatletter
\refstepcounter{figure}\@makecaption{Fig. \thefigure}{Four-controller dependency graph of Listing 16. Nodes labeled produce and observe are codelet dispatches; nodes labeled n2one merge, group ready, and one2n fork are collective bookkeeping, annotated for readability.}
\makeatother
\end{minipage}
\par\vspace{8pt}

\vspace{8pt}
\begin{lstlisting}[caption={Four-controller collective example: two collective phase pairs over four controllers.}]
#include <acai.h>
#define CONTROLLERS 4
/* Shared device data: one value is produced by each controller. */
__device__ static int values[CONTROLLERS];
__codelet__ static void produce(int controller) {
  values[controller] = controller + 1;
  printf("produce c%d = %d\n", controller, values[controller]);
}
__codelet__ static void observe(int controller) {
  int total = 0;
  for (int i = 0; i < CONTROLLERS; ++i)
    total += values[i];
  printf("observe c%d: total = %d\n", controller, total);
}
__global__ static void collective_demo(void) {
  int controller = (int)ac_thread_id;
  ac_dep produced = ac_core_v(0, 0, 0, produce, controller);
  ac_dep gathered = ac_n2one(produced, 0, CONTROLLERS, 1);
  ac_dep released = ac_one2n(gathered, 0, CONTROLLERS, 1);
  ac_dep observed = ac_core_v(released, 0, 0, observe, controller);
  ac_dep observers_done = ac_n2one(observed, 0, CONTROLLERS, 1);
  ac_dep all_done = ac_one2n(observers_done, 0, CONTROLLERS, 1);
  ac_start(all_done, 0, 0);
}
int main(void) {
  collective_demo<<<CONTROLLERS>>>();
#if __ACAI__
  sleep(2);
  acaiDeviceReset();
#endif
  return 0;
}
\end{lstlisting}
\vspace{8pt}

The order of the produce lines in the asynchronous run is not fixed. The first collective establishes the required phase boundary: every observe codelet prints total = 10.

\vspace{8pt}
\noindent\begin{minipage}{\columnwidth}
\begin{lstlisting}[caption={Raw command transcript for the collective example in asynchronous and synchronous configurations. Ports are run-specific.}]
$ cc=$AMPCC_PATH/bin/clang
$ src=multicontroller_collective.c
$ $cc -x acai $src -o multicontroller_async
$ AMPERE_USE_Q=1 ./multicontroller_async
Server started successfully. Listening on: localhost:40439
produce c2 = 3
produce c1 = 2
produce c3 = 4
produce c0 = 1
observe c0: total = 10
observe c1: total = 10
observe c2: total = 10
observe c3: total = 10
[Device] Successfully connected to localhost:40439 (aa01-j)

$ env -u AMPERE_USE_Q $cc -DACAI_SYNC -x acai $src -o multicontroller_sync
$ RPC_PORT=50182 env -u AMPERE_USE_Q ./multicontroller_sync
Server started successfully. Listening on: localhost:50182
Launching a kernel _ZL15collective_demov from handle 0xe142080047b0
  (kernel_args=0xe142100065a0, thread_count=4)
produce c0 = 1
produce c1 = 2
produce c2 = 3
produce c3 = 4
observe c0: total = 10
observe c3: total = 10
observe c1: total = 10
observe c2: total = 10
[Device] Successfully connected to localhost:50182 (aa01-emu)
\end{lstlisting}
\end{minipage}
\par

The fallback trace has a different interleaving, but all four observers again print total = 10. The server log of the synchronous run reports thread\_count=4, confirming that this is a four-controller fallback harness rather than the single-controller serial path.

\section{Two-Level Collective Over Sixteen Controllers}
Listing 18 constructs the controller program that produces the two-level graph in Figure 7. Every controller first dispatches job0. The four controller ranges then build branches of increasing depth: controllers 0--3 dispatch one job1 before their local collective, controllers 4--7 dispatch two job2 instances, controllers 8--11 dispatch three job3 instances, and controllers 12--15 dispatch four job4 instances. Each local \texttt{ac\_n2one}/\texttt{ac\_one2n} pair converges and releases its corresponding four-controller range, after which the branch dispatches one final instance of its job. A second pair of collectives converges all sixteen branch terminals, releases the controllers to job5, and \texttt{ac\_start} joins the graph to device control flow.

The test defines only the required controller count; all four group boundaries are derived from it. Both graph-enabled execution and synchronous fallback complete the same two-level collective and print the terminal message from controller zero.

\vspace{8pt}
\newpage
\begin{lstlisting}[caption={Two-level collective over sixteen controllers: four local collective pairs followed by an all-controller collective pair.}, basicstyle=\ttfamily\fontsize{8pt}{9.5pt}\selectfont]
#include <acai.h>

#define N 16

__codelet__ static void job0(int c) { (void)c; }
__codelet__ static void job1(int c) { (void)c; }
__codelet__ static void job2(int c) { (void)c; }
__codelet__ static void job3(int c) { (void)c; }
__codelet__ static void job4(int c) { (void)c; }

__codelet__ static void job5(int c) {
  if (c == 0)
    printf("two-level collective complete\n");
}

__global__ static void two_level_collective(void) {
  int c = (int)ac_thread_id;
  ac_dep hj0 = ac_core_v(0, 0, 0, job0, c);

  if (c < N / 4) {
    ac_dep hj1 = ac_core_v(hj0, 0, 0, job1, c);
    hj1 = ac_n2one(hj1, 0, N / 4, 1);
    hj1 = ac_one2n(hj1, 0, N / 4, 1);
    hj0 = ac_core_v(hj1, 0, 0, job1, c);
  } else if (c < N / 2) {
    ac_dep hj2 = ac_core_v(hj0, 0, 0, job2, c);
    hj2 = ac_core_v(hj2, 0, 0, job2, c);
    hj2 = ac_n2one(hj2, N / 4, N / 4, 1);
    hj2 = ac_one2n(hj2, N / 4, N / 4, 1);
    hj0 = ac_core_v(hj2, 0, 0, job2, c);
  } else if (c < 3 * N / 4) {
    ac_dep hj3 = ac_core_v(hj0, 0, 0, job3, c);
    hj3 = ac_core_v(hj3, 0, 0, job3, c);
    hj3 = ac_core_v(hj3, 0, 0, job3, c);
    hj3 = ac_n2one(hj3, N / 2, N / 4, 1);
    hj3 = ac_one2n(hj3, N / 2, N / 4, 1);
    hj0 = ac_core_v(hj3, 0, 0, job3, c);
  } else {
    ac_dep hj4 = ac_core_v(hj0, 0, 0, job4, c);
    hj4 = ac_core_v(hj4, 0, 0, job4, c);
    hj4 = ac_core_v(hj4, 0, 0, job4, c);
    hj4 = ac_core_v(hj4, 0, 0, job4, c);
    hj4 = ac_n2one(hj4, 3 * N / 4, N / 4, 1);
    hj4 = ac_one2n(hj4, 3 * N / 4, N / 4, 1);
    hj0 = ac_core_v(hj4, 0, 0, job4, c);
  }

  ac_dep hj5 = ac_n2one(hj0, 0, N, 1);
  hj5 = ac_one2n(hj5, 0, N, 1);
  hj5 = ac_core_v(hj5, 0, 0, job5, c);
  ac_start(hj5, 0, 0);
}

int main(void) {
  two_level_collective<<<N>>>();
#if __ACAI__
  sleep(2);
  acaiDeviceReset();
#endif
  return 0;
}
\end{lstlisting}
\vspace{8pt}

In both executions job5 reaches controller zero only after the second, all-controller collective. The common terminal message therefore confirms that both paths complete the same constructed graph.

\vspace{8pt}
\noindent\begin{minipage}{\columnwidth}
\vspace{10pt}
\begin{lstlisting}[caption={Raw command transcript for the two-level collective in asynchronous and synchronous configurations.}]
$ source ~/acai-sdk/.vex-output/setup_env.sh
$ cc=$AMPCC_PATH/bin/clang
$ src=.../examples/two_level_collective.c
$ $cc -x acai $src -o two_level_async
$ AMPERE_USE_Q=1 ./two_level_async
Server started successfully. Listening on: localhost:60071
two-level collective complete
[Device] Successfully connected to localhost:60071 (aa01-j)

$ source ~/acai-sdk/.vex-output/setup_env.sh
$ cc=$AMPCC_PATH/bin/clang
$ src=.../examples/two_level_collective.c
$ env -u AMPERE_USE_Q $cc -DACAI_SYNC -x acai $src -o two_level_sync
$ RPC_DEBUG=1 stdbuf -oL -eL \
    .../rpc/emu-rpc-device -p 50187 \
    > sync.stdout 2> sync.stderr &
$ RPC_PORT=50187 env -u AMPERE_USE_Q ./two_level_sync
[Device] Successfully connected to localhost:50187 (aa01-emu)

Server started successfully. Listening on: localhost:50187

[SERVER] Received DeviceInfo request
Loading the image: /tmp/acai-kernel.so.yESCUV

[SERVER] Received malloc request
> in devMalloc(): .../rpc/virtual_device.cpp:138
malloc size: 8
Launching a kernel _ZL20two_level_collectivev from handle 0xf73d880047b0
  (kernel_args=0xf73d900065a0, thread_count=16)
Found the symbol of __entry___ZL20two_level_collectivev: 0xf73d957c4710
two-level collective complete
\end{lstlisting}
\end{minipage}
\par

\par\vspace{8pt}
\noindent\begin{minipage}{\columnwidth}
\centering
\includegraphics[width=\columnwidth]{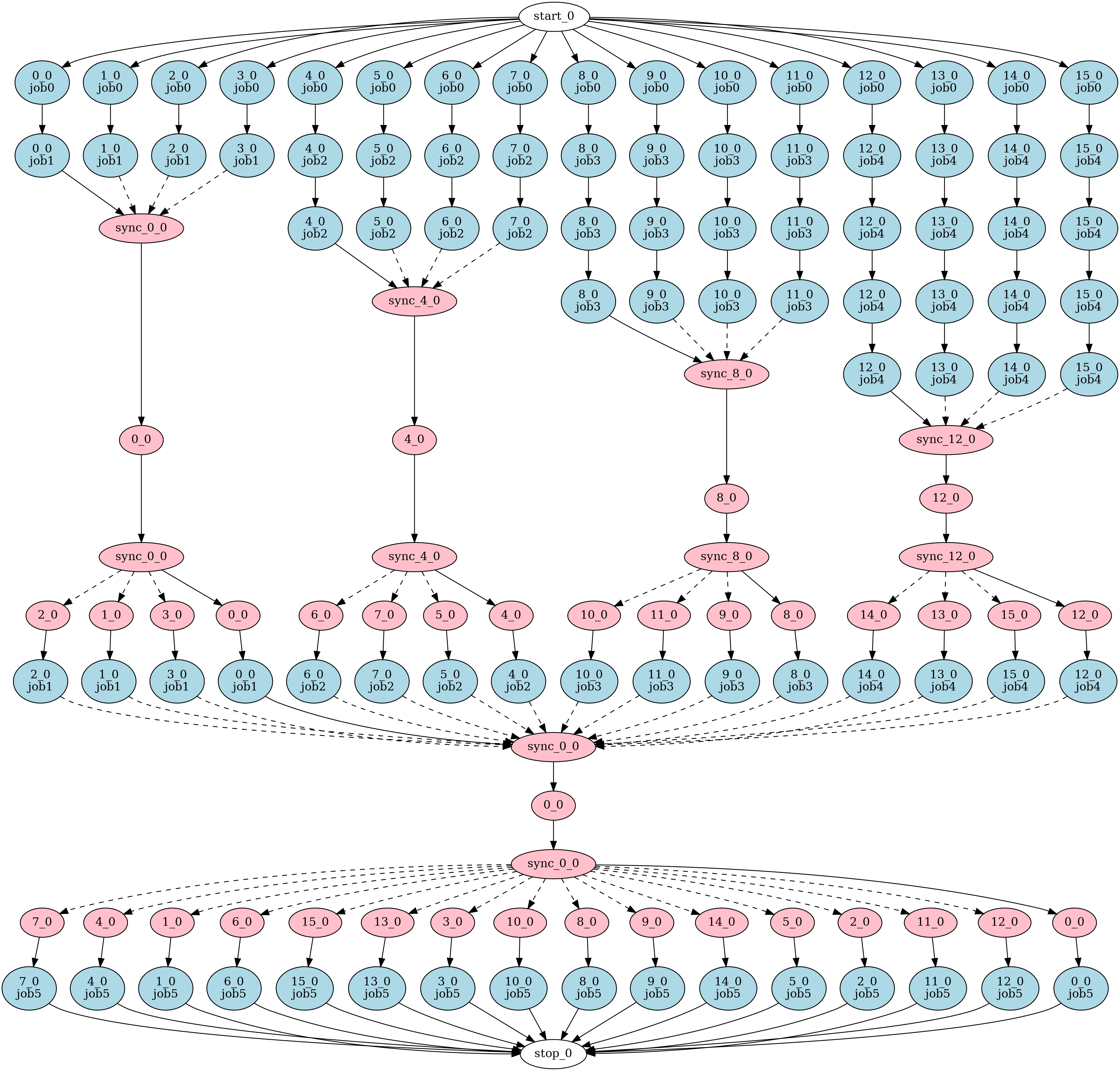}
\par\makeatletter
\refstepcounter{figure}\@makecaption{Fig. \thefigure}{Two-level merge over 16 controllers, dumped by the ACAI runtime. Nodes labeled job0 through job5 are typed codelet dispatches; the sync nodes are collective synchronization bookkeeping for \texttt{ac\_n2one} and \texttt{ac\_one2n}, and dashed edges are follower-controller paths emitted by the runtime.}
\makeatother
\end{minipage}
\par\vspace{8pt}


\begin{thebibliography}{99}
\bibitem{ref1} J. Nickolls, I. Buck, M. Garland, and K. Skadron, ``Scalable parallel programming with CUDA: Is CUDA the parallel programming model that application developers have been waiting for?'' Queue, vol. 6, no. 2, pp. 40--53, 2008, \href{https://doi.org/10.1145/1365490.1365500}{DOI:10.1145/1365490.1365500}.
\bibitem{ref2} J. E. Stone, D. Gohara, and G. Shi, ``OpenCL: A parallel programming standard for heterogeneous computing systems,'' Computing in Science \& Engineering, vol. 12, no. 3, pp. 66--73, 2010, \href{https://doi.org/10.1109/MCSE.2010.69}{DOI:10.1109/MCSE.2010.69}.
\bibitem{ref3} J. Wang and S. Yalamanchili, ``Characterization and analysis of dynamic parallelism in unstructured GPU applications,'' in 2014 IEEE International Symposium on Workload Characterization, 2014, pp. 51--60, \href{https://doi.org/10.1109/IISWC.2014.6983039}{DOI:10.1109/IISWC.2014.6983039}.
\bibitem{ref4} Y. Yang and H. Zhou, ``CUDA-NP: Realizing nested thread-level parallelism in GPGPU applications,'' in Proceedings of the 19th ACM SIGPLAN Symposium on Principles and Practice of Parallel Programming, 2014, pp. 93--106, \href{https://doi.org/10.1145/2555243.2555254}{DOI:10.1145/2555243.2555254}.
\bibitem{ref5} H. Li, D. Yu, A. Kumar, and Y.-C. Tu, ``Performance modeling in CUDA streams---a means for high-throughput data processing,'' in 2014 IEEE International Conference on Big Data, 2014, pp. 301--310, \href{https://doi.org/10.1109/BigData.2014.7004245}{DOI:10.1109/BigData.2014.7004245}.
\bibitem{ref6} A. Udupa, R. Govindarajan, and M. J. Thazhuthaveetil, ``Software pipelined execution of stream programs on GPUs,'' in 2009 International Symposium on Code Generation and Optimization, 2009, pp. 200--209, \href{https://doi.org/10.1109/CGO.2009.20}{DOI:10.1109/CGO.2009.20}.
\bibitem{ref7} A. Duran, E. Ayguadé, R. M. Badia et al., ``OmpSs: A proposal for programming heterogeneous multi-core architectures,'' Parallel Processing Letters, vol. 21, no. 2, pp. 173--193, 2011, \href{https://doi.org/10.1142/S0129626411000151}{DOI:10.1142/S0129626411000151}.
\bibitem{ref8} T. Gautier, J. V. F. Lima, N. Maillard, and B. Raffin, ``XKaapi: A runtime system for data-flow task programming on heterogeneous architectures,'' in 2013 IEEE 27th International Symposium on Parallel and Distributed Processing, 2013, pp. 1299--1308, \href{https://doi.org/10.1109/IPDPS.2013.66}{DOI:10.1109/IPDPS.2013.66}.
\bibitem{ref9} M. Bauer, S. Treichler, E. Slaughter, and A. Aiken, ``Legion: Expressing locality and independence with logical regions,'' in 2012 International Conference for High Performance Computing, Networking, Storage and Analysis, 2012, pp. 1--11, \href{https://doi.org/10.1109/SC.2012.71}{DOI:10.1109/SC.2012.71}.
\bibitem{ref10} Q. Meng, A. Humphrey, and M. Berzins, ``The Uintah framework: A unified heterogeneous task scheduling and runtime system,'' in 2012 SC Companion: High Performance Computing, Networking Storage and Analysis, 2012, pp. 2441--2448, \href{https://doi.org/10.1109/SCC.2012.6674233}{DOI:10.1109/SCC.2012.6674233}.
\bibitem{ref11} B. Peterson, A. Humphrey, J. Schmidt, and M. Berzins, ``Addressing global data dependencies in heterogeneous asynchronous runtime systems on GPUs,'' in Proceedings of the Third International Workshop on Extreme Scale Programming Models and Middleware, 2017, pp. 1--8, \href{https://doi.org/10.1145/3152041.3152082}{DOI:10.1145/3152041.3152082}.
\bibitem{ref12} B. Peterson, A. Humphrey, D. Sunderland et al., ``Automatic halo management for the Uintah GPU-heterogeneous asynchronous many-task runtime,'' International Journal of Parallel Programming, vol. 47, no. 5--6, pp. 1086--1116, 2019, \href{https://doi.org/10.1007/s10766-018-0619-1}{DOI:10.1007/s10766-018-0619-1}.
\bibitem{ref13} NVIDIA Corporation, CUDA Programming Guide, NVIDIA Corporation, URL:\url{https://docs.nvidia.com/cuda/cuda-programming-guide/}.
\bibitem{ref14} T. Lengauer and R. E. Tarjan, ``A fast algorithm for finding dominators in a flowgraph,'' ACM Transactions on Programming Languages and Systems, vol. 1, no. 1, pp. 121--141, 1979, \href{https://doi.org/10.1145/357062.357071}{DOI:10.1145/357062.357071}.
\bibitem{ref15} J. Ferrante, K. J. Ottenstein, and J. D. Warren, ``The program dependence graph and its use in optimization,'' ACM Transactions on Programming Languages and Systems, vol. 9, no. 3, pp. 319--349, 1987, \href{https://doi.org/10.1145/24039.24041}{DOI:10.1145/24039.24041}.
\bibitem{ref16} S. Zuckerman, R. Knauerhase, G. R. Gao, and J. Suetterlein, ``Using a `codelet' program execution model for exascale machines: position paper,'' in Proceedings of the 1st International Workshop on Adaptive Self-Tuning Computing Systems for the Exaflop Era (EXADAPT), 2011, URL:\url{https://perso.etis-lab.fr/zuckerman/papers/workshops/exadapt-2011.pdf}.
\bibitem{ref17} J. Suetterlein, S. Zuckerman, and G. R. Gao, ``An implementation of the codelet model,'' in Euro-Par 2013: Parallel Processing, Lecture Notes in Computer Science, vol. 8097, Springer, 2013, pp. 633--644, \href{https://doi.org/10.1007/978-3-642-40047-6_63}{DOI:10.1007/978-3-642-40047-6\_63}.
\bibitem{ref18} Khronos OpenCL Working Group, OpenCL 2.0 Specification, The Khronos Group, 2015, URL:\url{https://registry.khronos.org/OpenCL/specs/opencl-2.0.pdf}.
\bibitem{ref19} M. Frigo, C. E. Leiserson, and K. H. Randall, ``The implementation of the Cilk-5 multithreaded language,'' in Proceedings of the ACM SIGPLAN Conference on Programming Language Design and Implementation (PLDI), 1998, pp. 212--223, \href{https://doi.org/10.1145/277650.277725}{DOI:10.1145/277650.277725}.
\bibitem{ref20} T. B. Schardl and I.-T. A. Lee, ``OpenCilk: A modular and extensible software infrastructure for fast task-parallel code,'' in Proceedings of the 28th ACM SIGPLAN Symposium on Principles and Practice of Parallel Programming, 2023, pp. 189--203, \href{https://doi.org/10.1145/3572848.3577509}{DOI:10.1145/3572848.3577509}.
\bibitem{ref21} T. B. Schardl, W. S. Moses, and C. E. Leiserson, ``Tapir: Embedding fork--join parallelism into LLVM's intermediate representation,'' in Proceedings of the 22nd ACM SIGPLAN Symposium on Principles and Practice of Parallel Programming, 2017, pp. 249--265, \href{https://doi.org/10.1145/3018743.3018758}{DOI:10.1145/3018743.3018758}.
\bibitem{ref22} The Khronos SYCL Working Group, ``SYCL 2020 specification,'' The Khronos Group, 2020, URL:\url{https://registry.khronos.org/SYCL/}.
\bibitem{ref23} R. Keryell, R. Reyes, and L. Howes, ``Khronos SYCL for OpenCL: A tutorial,'' in Proceedings of the 3rd International Workshop on OpenCL, 2015, pp. 1--1, \href{https://doi.org/10.1145/2791321.2791345}{DOI:10.1145/2791321.2791345}.
\bibitem{ref24} NVIDIA Corporation, ``CUDA dynamic parallelism,'' CUDA Programming Guide, accessed Nov. 2026; URL:\url{https://docs.nvidia.com/cuda/cuda-programming-guide/04-special-topics/dynamic-parallelism.html}.
\bibitem{ref25} NVIDIA Corporation, ``CUDA Graphs,'' in CUDA Programming Guide, 2025. [Online]. Available: \url{https://docs.nvidia.com/cuda/archive/13.1.0/cuda-programming-guide/04-special-topics/cuda-graphs.html}
\bibitem{ref26} E. Ayguadé, R. M. Badia, D. Cabrera et al., ``A proposal to extend the OpenMP tasking model for heterogeneous architectures,'' in Evolving OpenMP in an Age of Extreme Parallelism, 2009, pp. 154--167, \href{https://doi.org/10.1007/978-3-642-02303-3_13}{DOI:10.1007/978-3-642-02303-3\_13}.
\bibitem{ref27} S. Royuela, A. Duran, and X. Martorell, ``Compiler automatic discovery of OmpSs task dependencies,'' in Languages and Compilers for Parallel Computing, 2013, pp. 234--248, \href{https://doi.org/10.1007/978-3-642-37658-0_16}{DOI:10.1007/978-3-642-37658-0\_16}.
\bibitem{ref28} M. Dominiak, G. Evtushenko, L. Baker, L. R. Teodorescu, L. Howes, K. Shoop, M. Garland, E. Niebler, and B. A. Lelbach, ``std::execution,'' ISO/IEC JTC1/SC22/WG21 paper P2300R10, 2024, URL:\url{https://wg21.link/P2300}.
\bibitem{ref29} T.-W. Huang and Y. Lin, ``Concurrent CPU-GPU task programming using modern C++,'' in 2022 IEEE International Parallel and Distributed Processing Symposium Workshops, 2022, pp. 588--597, \href{https://doi.org/10.1109/IPDPSW55747.2022.00099}{DOI:10.1109/IPDPSW55747.2022.00099}.
\bibitem{ref30} A. Li, G.-J. van den Braak, H. Corporaal, and A. Kumar, ``Fine-grained synchronizations and dataflow programming on GPUs,'' in Proceedings of the 29th ACM International Conference on Supercomputing, 2015, pp. 109--118, \href{https://doi.org/10.1145/2751205.2751232}{DOI:10.1145/2751205.2751232}.
\bibitem{ref31} A. Parravicini, A. Delamare, M. Arnaboldi, and M. D. Santambrogio, ``DAG-based scheduling with resource sharing for multi-task applications in a polyglot GPU runtime,'' in 2021 IEEE International Parallel and Distributed Processing Symposium, 2021, pp. 111--120, \href{https://doi.org/10.1109/IPDPS49936.2021.00020}{DOI:10.1109/IPDPS49936.2021.00020}.
\bibitem{ref32} G. Bosilca, R. J. Harrison, T. Hérault et al., ``The template task graph (TTG)---an emerging practical dataflow programming paradigm for scientific simulation at extreme scale,'' in 2020 IEEE/ACM Fifth International Workshop on Extreme Scale Programming Models and Middleware, 2020, pp. 1--7, \href{https://doi.org/10.1109/ESPM251964.2020.00011}{DOI:10.1109/ESPM251964.2020.00011}.
\bibitem{ref33} T. Ben-Nun, J. de Fine Licht, A. N. Ziogas, T. Schneider, and T. Hoefler, ``Stateful dataflow multigraphs: A data-centric model for performance portability on heterogeneous architectures,'' in Proceedings of the International Conference for High Performance Computing, Networking, Storage and Analysis, 2019, pp. 1--14, \href{https://doi.org/10.1145/3295500.3356173}{DOI:10.1145/3295500.3356173}.
\end{thebibliography}
\end{document}